\documentclass{aa}  

\usepackage{graphicx}
\usepackage[compatibility=false]{caption}
\usepackage{subcaption}
\usepackage{xcolor}
\usepackage{amsmath}
\usepackage{amssymb}
\usepackage{mathtools}
\usepackage{amsfonts}
\usepackage{longtable}
\usepackage{natbib}
\usepackage{booktabs}
\usepackage[percent]{overpic}
\usepackage{float}
\usepackage{tikz}
\usetikzlibrary{arrows.meta, positioning, shapes.geometric, fit, backgrounds, calc}
\usepackage{booktabs}
\usepackage{adjustbox}
\usepackage[T1]{fontenc}
\usepackage{newtxtext,newtxmath}

\usepackage{multirow}
\usepackage[amsmath,thmmarks]{ntheorem}
\usepackage[normalem]{ulem}

\theoremseparator{.}
\theorembodyfont{\normalfont} 
{\bfseries}{\itshape}
\usepackage{float}
\usepackage{enumitem}
\usepackage{lipsum}
\usepackage{indentfirst}
\usepackage{hyperref}
\hypersetup{colorlinks=true,linkcolor=blue,citecolor=blue,filecolor=blue,urlcolor=blue}
\makeatletter
\@fleqnfalse
\makeatother
\usepackage{placeins} 
\usepackage{booktabs}
\usepackage{siunitx}  
\usepackage{multirow}
\usepackage{rotating}
\usepackage{longtable}
\usepackage{pdflscape}
\usepackage{makecell}
\usepackage{amsmath}
\usepackage{cuted}
\usepackage{capt-of}
\usepackage{lineno}

\begin{document} 

   \title{Accretion in massive young stars -- I}

   \subtitle{X-Shooter diagnostics challenge magnetospheric accretion}
   \titlerunning{Accretion in massive young stars -- I}

   \author{L. Fullana-García
          \inst{1}\fnmsep \inst{2},
          I. Mendigutía \inst{1}, B. Montesinos \inst{1}, M. Vioque \inst {3},
          R.D. Oudmaijer \inst{4}\fnmsep \inst{5},
          G. Meeus \inst{6}\fnmsep \inst{7},
          E. Koumpia \inst{8}\fnmsep \inst{9},\\
          W.J. de Wit \inst{8},
          S.D. Brittain \inst{10},
          E. Fiorellino  \inst{11}\fnmsep \inst{12},
          R. Fedriani \inst{13},  
          A.J. Frost \inst{8},
          J. Dodd \inst{5},
          D. Baines \inst{14}
          }
     \authorrunning{Fullana-García, Mendigutía, Montesinos et al.}     

   \institute{Centro de Astrobiología (CSIC-INTA), ESA-ESAC Campus, 28692, Villanueva de la Cañada, Madrid, Spain
              \email{lfullana@cab.inta-csic.es}
              \and
              Departamento de Física de la Tierra y Astrofísica, Facultad de Ciencias Físicas, Universidad Complutense de Madrid, E-28040, Madrid, Spain
              \and
              European Southern Observatory, Karl-Schwarzschild-Str. 2, 85748 Garching bei München, Germany
              \and
              Royal Observatory of Belgium, Ringlaan 3, 1180 Brussels, Belgium
              \and
              School of Physics \& Astronomy, University of Leeds, Woodhouse Lane, LS2 9JT Leeds, UK
              \and
              Departamento de Física Teórica, Módulo 15, Universidad Autónoma de Madrid, 28049 Madrid, Spain
              \and
              Centro de Investigación Avanzada en Física Fundamental (CIAFF), Universidad Autónoma de Madrid, 28049 Madrid, Spain
              \and
              ESO Vitacura, Alonso de Córdova 3107 Vitacura, Casilla, 19001 Santiago, Chile
              \and
              Joint ALMA Observatory, Alonso de Cordova 3107, Vitacura, Santiago, Chile
              \and
              Department of Physics and Astronomy, Clemson University, Clemson, SC 29634-0978, USA
              \and
              Dipartimento di Fisica e Astronomia “Augusto Righi”, Alma Mater Studiorum – Università di Bologna, Bologna, Italy
              \and
              INAF—Osservatorio Astronomico di Trieste, Trieste, Italy
              \and
              Instituto de Astrofísica de Andalucía, CSIC, Glorieta de la Astronomía s/n, 18008 Granada, Spain
              \and
              European Space Agency (ESA), ESAC, Villanueva de la Cañada (Madrid), Spain
             }

   \date{Received August 17, 2026; accepted November 19, 2026}

  \abstract 
   {The mechanism by which massive young stellar objects (MYSOs) accrete material from their circumstellar disks is unknown; hence, their mass accretion rates are highly uncertain.}
   {In order to contribute to address this issue, we conducted a comprehensive analysis of accretion in MYSOs. The main goal of this first paper in a series is to test whether disk-to-star accretion in MYSOs is governed by the same magnetospheric accretion (MA) mechanism that operates in lower-mass sources.}
   {We analyzed the near-ultraviolet, optical, and near-infrared spectra of a sample of 26 MYSOs (8 -- 44 M$_{\odot}$, $<$ 1 Myr) that could be observed with X-Shooter/Very Large Telescope. We measured widths, fluxes, and luminosities and classified the profiles of the main emission lines (Balmer series, \ion{He}{I}, \ion{Ca}{II}, \ion{Fe}{I}, etc.). Continuum excesses in the Balmer region of the spectra (3300 -- 3500 \AA) were also derived. Results were analyzed and discussed in terms of the MA scenario.}
   {The pattern of emission line widths observed in the sample are consistent with the presence of infalling material. However, emission line velocities and ratios in the majority of MYSOs are different than those for lower-mass sources. These differences indicate denser and more optically thick emitting regions extending closer to the stellar surfaces than expected if disks were magnetically truncated. Line profiles of MYSOs also differ from their lower-mass counterparts. In particular, we observe a total absence of inverse P-Cygni profiles in our sample, which is inconsistent with MA working in MYSOs. Furthermore, classical MA shock models largely fail to reproduce the observed Balmer excesses under realistic filling factors.}
   {This work presents the most complete X-Shooter spectroscopic database and analysis of MYSOs to date. Our results provide robust evidence that the MA scenario valid for lower-mass sources cannot be applied to massive stars. Thus, current empirical calibrations relating accretion and line luminosities of lower-mass stars cannot be extrapolated to the high-mass regime. Our observations can nonetheless be reconciled with the alternative boundary layer (BL) scenario. This work constitutes a solid foundation for deriving reliable, BL-based mass accretion rates and empirical calibrations for MYSOs in a forthcoming paper.}


   \maketitle
\nolinenumbers

\section{Introduction}

Massive stars ($>$ 8 M$_{\odot}$) represent only $\sim 1 \%$ of the stars in the Galaxy \citep{Kroupa_2001}, and yet they dominate the transfer of kinetic and radiation energy to the interstellar medium and its enrichment with heavy elements, particularly through supernova explosions at the end of their lives. In spite of their major role, the formation of massive stars is not well understood \citep{Beuther_2008,Tan_2014}. Although an accurate characterization of accretion is crucial to understand how stars gather their final masses, the evolution of protoplanetary disks \citep[e.g. the review in][]{Manara_2023}, and even star formation rates at galactic scales \citep[e.g.,][]{Mendigutia18,Jiao2025}, mass accretion rates of massive young stellar objects (MYSOs; $>$ 8 M$_{\odot}$, $<$ 1 Myr) are highly uncertain. Besides their scarcity and large distances, two main reasons explain this poor understanding of accretion in MYSOs. First, most remain embedded in their natal envelopes until they reach the main sequence (MS), and thus are observable only at infrared (IR) and longer wavelengths. Second, the physical mechanism that drives accretion in these sources is unknown.

It is well settled that circumstellar disks are common around all types of young stars, including the most massive \citep[e.g.,][and references therein]{Beltran_2016}. Interestingly, the disk dissipation timescale of MYSOs is typically longer than the time needed to reach the MS \citep[e.g.,][]{Zinnecker_2007}. Thus, massive stars start to burn hydrogen when they are still accreting, and most remain embedded in their optically thick envelopes along the whole pre-MS phase. As a result, the majority of MYSOs are bright in the IR and for most we do not have direct observational access to the accretion emission, which peaks at ultraviolet (UV) and optical wavelengths shortward of the Balmer jump \citep[$\lambda<$ 3646 \AA; e.g., the review in ][and references therein]{Mendigutia_2020}.

On the other hand, the physical mechanism that drives accretion in MYSOs may differ from that in lower-mass stars. The accepted mechanism driving disk-to-star accretion in low-mass classical T Tauri (CTTS) stars ($<$ 2 M$_{\odot}$) is the magnetospheric accretion (MA) scenario \citep{Uchida_85,Koenigl_91,Shu_94}. This scenario requires a large-scale stellar magnetic field strong enough to truncate the inner disk at a few stellar radii, forcing the gas to leave the disk and flow along magnetic field lines until it shocks onto the central star at high latitudes. Infalling material crossing the observer's line of sight can absorb continuum photons from the stellar surface or the accretion shock, giving rise to inverse P-Cygni profiles, which are regarded as one of the strongest observational signatures of MA \citep[e.g.,][]{Hartmann94}. These and other line profiles, as well as Balmer excesses resulting from accretion shocks that characterize CTTS, are naturally reproduced under the MA scenario \citep[e.g.,][]{Edwards_1994,Calvet_1998,Muzerolle98}, providing mass accretion rates as a result of the fitting procedure \citep[e.g.,][]{Kurosawa06,Lima10,Ingleby13,Manara16,Pittman2022,Pittmman2025}.

Although the MA paradigm has been successfully extended to reproduce line profiles and continuum Balmer excesses of stars more massive than CTTS \citep{Muzerolle_2004,Donehew11,Mendigutia_2011,Fairlamb_2015}, pioneering works based on spectro-polarimetry \citep{Vink_2002,Vink_2005} and interferometry \citep{Eisner_2004} suggested that the accretion scenario changes within the Herbig Ae/Be regime (2 -- 8 M$_{\odot}$), which is now supported by different lines of evidence \citep[e.g., the reviews in][and references therein]{Mendigutia_2020, Brittain_2023}. This departure from the MA paradigm may become even more pronounced in MYSOs. These stars are not expected to possess convective envelopes at any time of their early stellar evolution, and therefore their stellar magnetic fields are likely weak or absent \citep[e.g.,][]{Alecian_2013,Villebrun2019,Mendi26}, consistent with the very low incidence of magnetic fields among massive MS stars \citep[]{Grunhut17,Petit19}. As a consequence, the stellar magnetosphere may be unable to truncate the inner disk and channel the accreting gas, challenging the applicability of the MA scenario toward higher stellar masses. This raises doubts about whether the well-known empirical calibrations that are commonly used to derive accretion rates from emission line luminosities \citep[e.g.,][]{Alcala_2017,Fairlamb_2017,Fiorellino2025} can be applied to MYSOs \citep{Pomohaci2017,Reyes2026}, given that these calibrations use accretion luminosities inferred from MA.

The proposed alternative to MA is the boundary layer (BL) accretion scenario \citep[e.g.,][]{Mendigutia_2020,Wichittanakom2020,Vioque_2022,Rogers_FWHM}. In this view, gas inner disks and stars are directly connected through the BL, defined as an annulus very close to the stellar surface where the disk gas drastically reduces its angular velocity until it falls onto the central source \citep{Lynden_1974}. Boundary layer models have been developed to explain accretion of several astrophysical objects including white dwarfs or accreting protoplanets, without invoking magnetic fields \citep[e.g.,][]{Fisker05,Szulagyi20}. However, it is unclear whether MA or BL may explain the compact gaseous emission of massive stars revealed through interferometry \citep[e.g.,][]{Kraus_2008,Marcos-Arenal2021,Koumpia2023,Gravyty_2024} and which scenario is best suited for MYSOs.

In this series of papers, we conduct extensive research with the final goal of inferring robust mass accretion rates and accretion tracers of MYSOs. This first paper is devoted to investigate whether the MA scenario is suited to reproduce their observed emission-line and continuum properties. Our analysis takes advantage of the fact that the MYSOs in our sample have sufficiently low optical extinction to be observed with X-Shooter/Very Large Telescope (VLT), allowing us to simultaneously probe the Balmer jump in the near-UV and accretion-related emission lines at optical and near-IR wavelengths. Section \ref{sec:sample} describes the sample selection and data reduction. Section \ref{sec:results} presents our results in terms of emission lines and continuum excess characterization, while Section \ref{sec:analysis} analyzes and discusses their origin and implications. Finally, Section \ref{sec:conclusions} summarizes our main results and conclusions.

\section{Sample selection and observations}
\label{sec:sample}

The sample used in this work was selected from the studies in \citet{Vioque_2018}, \citet{Guzman_2021} and \citet{Vioque_2022}. Although these studies primarily focused on Herbig Ae/Be stars, their samples also included more massive objects extending well into the MYSO regime. In this work, MYSOs are defined as all those pre-MS stars more massive than 8$\,M_\odot$ regardless of their embeddedness. This mass threshold encompasses objects massive enough to ultimately end their lives as supernovae. We therefore follow the mass-based approach proposed by \citet{Zinnecker_2007}, rather than the more classical observational classification, which considers embeddedness as a criterion for identifying MYSOs (e.g., \citealt{Lumsden_2013}). Based on this definition, we selected 26 sources from the aforementioned studies. The main stellar parameters of the sample were derived by \citet{Guzman_2021} except for the stars using the “VOS” nomenclature, which come from \citet{Vioque_2022}. The sample's parameters are listed in Table \ref{tab:propiedades_estelares} and lie within the following ranges: 8 -- 44 $M_\odot$ for the stellar mass, 4 -- 29 $R_\odot$ for the stellar radius, and 8500 -- 31000 K for the effective temperature. While \citet{Vioque_2018}, \citet{Guzman_2021}, \citet{Vioque_2022}, and other studies refer to our sample as young stars due to the presence of IR excesses, emission lines, and ages $<$ 1 Myr based on pre-MS tracks and isochrones, a few sources have received additional classifications in the literature. We summarize the evidence further supporting the youth of each source in the sample in Appendix \ref{sec:appendix_1}, which also indicates the five stars whose nature remains ambiguous (last column of Fig. \ref{fig:tabla}). After a careful assessment, we conclude that excluding the previous sources does not significantly affect the statistical results and does not compromise the general conclusions reached in this work.

All sample stars are brighter than $G = 20$ mag. and were observed with the X-Shooter instrument at the Very Large Telescope \citep[VLT;][]{xshooter}, simultaneously covering a broad wavelength range (3100–25000 \AA) through the use of the UVB (3100 -- 5500 \AA), VIS (5400 -- 10200 \AA), and NIR (10000 -- 25000 \AA) arms. The observational information for each target, including the proposal ID, observing date, and the X-Shooter arms used, is summarized in Table \ref{tab:observaciones}.

Fifteen stars of the sample were observed as part of dedicated proposals (IDs: 112.25DM and 113.26FV; PI: Mendigutía). We used both wide ($5''$) and narrow ($0.5''$) slits for all three arms of the instrument. The narrow slit provides spectral resolutions of $R = 9700, 18400,$ and $11600$ (corresponding to velocity resolutions of $\sim 31$, $16$ and $26$ $km/s$) in the UVB, VIS, and NIR arms, respectively. The wide slit yields lower resolutions of $R = 3200, 5000$, and $4300$ ($\sim 94$, $60$, and $70$ $km/s$) for the same arms and was only used for flux calibration purposes. Response curves from standard stars observed on the same night were used for flux calibration.

The previous X-Shooter spectra were reduced using the 3.8 version of the ESO X-Shooter pipeline \citep{xshooter_pipeline}. The reduction pipeline handles all standard calibration steps, including the construction of master bias and dark frames, generation of master flat fields and order-trace tables, computation of the wavelength solution, and correction for instrumental flexures. Science frames were processed with the stare slit-mode recipes, which perform sky subtraction, order extraction, and wavelength and flux calibration. The final products are fully calibrated 1D and 2D spectra for the UVB, VIS, and NIR arms, resampled to a uniform wavelength grid and corrected for the instrument response. 

The X-Shooter spectra for the remaining 11 stars were obtained from ESO archival data from different observing programs (see Table \ref{tab:observaciones}). These spectra cover the same wavelength range with a similar spectral resolution, but were only obtained with a narrow slit ($0.5''$). For the archival data, nightly response curves from standard stars were used for flux calibration if the observations were made after 2015, while master response curves were used for the nine stars observed before 2015 (Table \ref{tab:observaciones}). 

Two stars, HD 76534 and HD 141926, were re-reduced using the current X-Shooter pipeline to correct artificial emission features present in earlier reductions. For these two stars, the NIR arm could not be properly reduced due to missing calibration data. Similarly, the targets WRAY 15-1435 and HD 313571 were not observed with the NIR arm. Consequently, the spectra of the previous four stars cover only the UVB and VIS arms, with a total wavelength range of 3100–10200 $\mathring{A}$. 

All spectra were corrected for telluric absorption using the ESO Molecfit pipeline \citep{molecfitI,molecfitII}. This tool fits a synthetic atmospheric transmission model to the observed spectra and applies the resulting correction. 

The narrow slit spectra were normalized to the continuum level of the corresponding wide slit observations in order to recover the absolute flux and minimize slit-loss effects. We carried out synthetic photometry on the flux calibrated spectra, leading to optical and near-IR magnitudes generally consistent with those available in the SIMBAD database \citep[][]{simbad}. This comparison suggests that photometric variability, if present, is typically smaller than $\sim$ 0.2 magnitudes in the X-Shooter wavelength range for the stars in our sample. Archival spectra were directly normalized to the optical continuum level inferred from photometric measurements in SIMBAD, due to the lack of wide slit data. It is noted, however, that the variability properties of the stars in the sample are unknown given the lack of multi-epoch campaigns specifically devoted to such stars. 

Finally, all spectra were corrected for interstellar extinction using the $A_V$ value derived for each star in \citet{Guzman_2021} (Table \ref{tab:propiedades_estelares}), the extinction law of \citet{Cardelli_1989}, and a total-to-selective extinction ratio $R_V = 3.1$. We note that this extinction treatment may not fully capture the circumstellar and environmental properties of all young stars \citep[e.g.,][]{Hernandez2004}. Nevertheless, the adoption of the previous extinction law and total-to-selective extinction ratio is common in the literature and ensures a consistent comparison. Figure \ref{fig:espectros_all} shows all the UVB, VIS and NIR X-Shooter spectra analyzed in this work. 

Given that multiplicity is frequent in massive stars \citep[e.g.,][and references therein]{Koumpia21,Frost25}, the whole sample was observed using Lucky Imaging with AstraLux \citep{Hormuth08}, reaching a contrast of $\sim$ 5 magnitudes at distances $\leq$ 1" in the z' band (Meeus et al. in prep). Although we find no companions at distances comparable to the $0.5''$ X-Shooter slit width, there are reports of such possible companions for a few stars in the sample (see Appendix \ref{sec:appendix_1} for details). Several of these companions are lower-mass sources with significantly lower temperatures, having little impact in our spectra. Nevertheless, contamination cannot be fully ruled out for very close (unresolved) companions or when the seeing could lead to additional emission from more distant sources being included in the spectrograph's slit.

\section{Results}
\label{sec:results}

\subsection{Line profiles}
\label{subsec:line_profiles}
\begin{figure*}[ht!] 
\centering
\includegraphics[width=\textwidth]{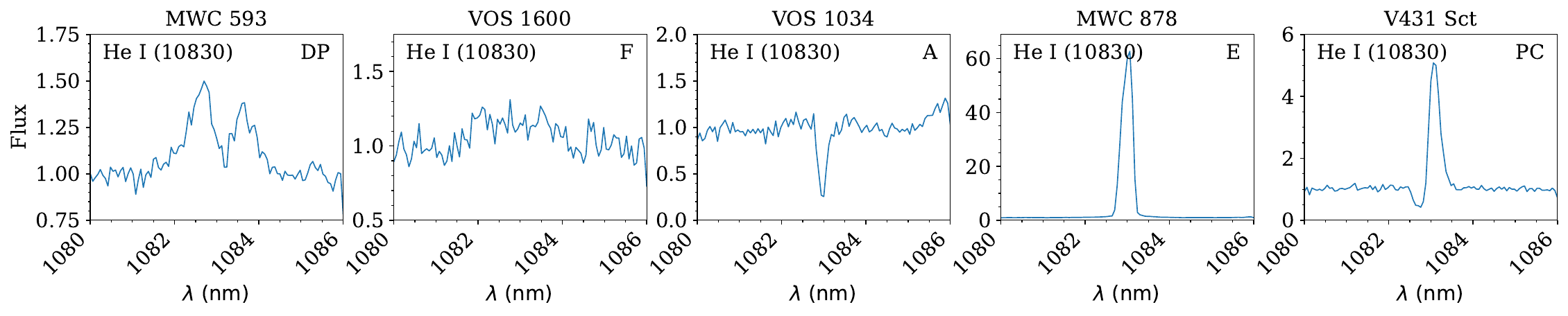}
\caption{Examples of the line profiles identified in our sample for He I ($\lambda 10830$). From left to right: Double-peaked (DP), featureless (F), absorption (A), emission (E), and P Cygni (PC). Inverse P-Cygni (IPC) profiles are not shown as these are not present in our sample.}
\label{fig:perfiles}
\end{figure*}

We classified the profiles of 34 emission lines that have been typically associated with accretion processes \citep[e.g.,][and references therein]{Mendigutia_2015,Fiorellino2025}, such as He {\sc i} ($\lambda5876$) and He {\sc i} ($\lambda10830$), as well as lines from the Balmer and Paschen series and other elements, including Ca, Mg, O, and Fe. Each line was assigned a profile type according to the method presented in \citet{Cauley_2014}, which distinguishes six categories: P-Cygni (PC), Inverse P-Cygni (IPC), Double-Peak (DP), Single Emission (E), Absorption (A), and Featureless (F). 
Figure \ref{fig:perfiles} shows an example of each line profile type identified in our sample. A statistical summary of the profile classifications is presented in Table \ref{tab:line_estadistica}, whereas the complete classification for each line and source is listed in Table \ref{tab:line_profile_characterization}. The star SAO 185668 is the only source in the sample without emission lines and therefore it will be excluded from the analysis in Sect. \ref{sec:analysis}, when such lines are involved. Nevertheless, SAO 185668 shows clear Balmer excess (Sect. \ref{sect:Balmer excess}), which is indicative of accretion.

\subsection{Line widths and luminosities}
\label{sec:widths_Ls}

We measured equivalent and line widths, line fluxes, and line luminosities of 28 emission lines that have been used in the empirical calibrations relating accretion and line luminosities in CTTS and Herbig Ae/Be stars by \citet{Alcala_2017} and \citet{Fairlamb_2017}, respectively. The circumstellar emission was quantified after correcting the observed spectra for the underlying photospheric absorption.
The individual photospheric spectra were computed using the codes \textsc{atlas} and \textsc{synthe} \citep{kurucz2014}. The models contain the elemental abundances and the stratification of the stellar
atmospheres as a function of temperature, gravity, metallicity, and
microturbulence velocity \citep{castelli2003}. The \textsc{atlas} code
allows us to interpolate a model atmosphere for any value of
temperature and gravity from a close model already computed in the
Castelli \& Kurucz grids. The spectral synthesis was carried out 
using \textsc{synthe}, with a resolution of $\lambda/\Delta\lambda\!=\!100\,000$ at 450 nm (0.0045 nm/pixel). The GNU-linux version of the codes by 
\citet{sbordone2005} was used.\footnote{The codes, models, and further 
information can be found at the URL: https://wwwuser.oats.inaf.it/fiorella.castelli/}. Subsequently, both the observed and the photospheric spectra were normalized and the corrected equivalent width was then derived as ${\rm EW_{corr} = EW_{obs} - EW_{phot}\cdot 10^{(-0.4\cdot \Delta m_{\lambda})}}$\footnote{We follow the usual convention adopting negative and positive EWs for emission and absorption lines, respectively.}, where EW$_{\rm obs}$ was measured from the observed spectrum and EW$_{\rm phot}$ was derived from the model computed for the same effective temperature and surface gravity as each target star. The latter was estimated from the stellar mass and radius as $\log g = 4.44 + \log(M_{*}/M_\odot) - 2\log(R_{*}/R_\odot)$. Uncertainties in the EW measurements were derived using the algorithm implemented in the STARLINK DIPSO software \citep{Dipso}, which accounts for four sources of error: (i) statistical uncertainties in the flux values within the line, (ii) statistical uncertainty in the continuum placement, (iii) systematic error in the continuum placement, and (iv) systematic error in the zero level. A detailed description of the implementation of these error contributions can be found in \citet{EW_errors}. We added a conservative uncertainty of $10\%$ of the measured EW to the value returned by DIPSO, to account for more realistic error bars mainly associated with the continuum level from which EWs are measured. 

Concerning the term $\Delta m_\lambda$, this represents the difference between the observed, dereddened magnitude and the intrinsic magnitude of the photospheric template. $\Delta m_\lambda$ may be estimated by comparing the flux calibrated spectra with the photospheric template. However, this would require to place the photospheric model on
an absolute flux scale using independently known stellar radius and distance, rather than being normalized to the observed continuum in a reference window, as we currently do (Sect. \ref{sect:Balmer excess}). The stellar radii and distances carry substantial relative uncertainties for several objects in our sample, which would propagate directly into $\Delta m_\lambda$ and, in many
cases, dominate over the current $\sim$ $10\%$ DIPSO-based uncertainties on the line EWs. In turn, optical spectroscopic line veiling is expected to be negligible for young stars with high effective temperatures \citep[e.g.,][]{Muzerolle_2004}. For these reasons, and for consistency with the literature \citep[e.g.,][]{Fairlamb_2017}, we follow the standard procedure by which $\Delta m_\lambda$ is assumed to be significant only in the near-IR due to excess thermal emission. We inferred $\Delta m_\lambda$ in the J, H, and K bands. The uncertainties in $\Delta m_\lambda$ were estimated by propagating the flux uncertainties of the observed spectra, yielding relative errors of $7\%$ in J band and $2\%$ in both H and K bands. 
 
Once the corrected equivalent width was determined, line fluxes were calculated as $F_{\rm line} = {\rm EW_{corr}} \cdot F_{\lambda}$, where $F_{\lambda}$ is the continuum flux density measured adjacent to the emission line. Line luminosities were then derived as $L_{\rm line} =4 \pi D^2 F_{\rm line}$,  where $D$ is the stellar distance. Error bars for the line fluxes consider the propagation of the ones in the EW and the adjacent continuum, and those for the line luminosities also include uncertainties in the distance. The resulting values for $\Delta m_\lambda$, EW$_{\rm corr}$, F$_{\rm line}$ and L$_{\rm line}$ for all lines analyzed are listed in Table \ref{tab:EW_corr}, Table \ref{tab:flux} and Table \ref{tab:luminosidad}.

Additionally, we measured the full width at half maximum (FWHM) of the Balmer, Paschen, and Brackett lines covered by the X-shooter spectral range. Using DIPSO, we measured the maximum intensity for each line and then determined the velocities corresponding to half of this value on either side of the line profile. The FWHM was then computed as the difference between both velocities. A conservative uncertainty of $10\%$ was adopted for all measurements. The FWHM values are listed in Table~\ref{tab:fwhm}.

\subsection{Balmer excess}
\label{sect:Balmer excess}

The Balmer excess ($\Delta D_{\rm B}$) was measured for all stars in the sample. That is defined as the emission above the intrinsic photospheric level at wavelengths shorter than the Balmer limit. We followed the method described in \citet{Mendigutia_2013} with minor modifications, which is summarized next. 

The individual photospheric spectra were computed as explained in Sect. \ref{sec:widths_Ls}. These photospheric models were normalized to the observed fluxes in the $4000 - 4400$ \AA~range, excluding regions strongly affected by emission lines when necessary. The Balmer excess was then computed as

\begin{equation}
    \Delta D_{\rm B} = 2.5 \log\left(\frac{F_{\rm obs}}{F_{\rm phot}}\right)
,\end{equation}

\noindent where $F_{\rm obs}$ and $F_{\rm phot}$ are the continuum fluxes of the dereddened X-Shooter spectrum and the photospheric model, respectively, measured in the $3300 - 3500 $ \AA~ interval.  
 
Uncertainties were estimated through error propagation, adopting the standard deviation of the continuum emission within the selected wavelength range as the uncertainty in the flux. Table \ref{tab:balmer_excess} lists the derived Balmer excesses and their uncertainties. For some stars the measured $\Delta D_{\rm B}$ values are consistent with being null due to spectral noise. For these objects the upper limits on $\Delta D_{\rm B}$ were inferred from their error bars. The measured Balmer excesses span between $\sim$ 0 and 1 magnitudes across the sample, with representative mean and median values of $\sim$ 0.30 and $\sim$ 0.22 magnitudes, respectively.

\begin{table}[htbp]
\centering
\small
\caption{Measured Balmer excesses.}
\label{tab:balmer_excess}
\begin{tabular}{lc}
\toprule
Star & $\Delta D_{\rm B}$ \\
 & (mag)\\
\midrule
MWC 137 & $0.56 \pm 0.07$ \\
HD 50083 & $0.26 \pm 0.06$ \\
Z CMa & $0.92 \pm 0.33$ \\
PDS 27 & $\leq 0.18$ \\
HD 76534 & $\leq 0.10$ \\
HD 87643 & $0.25 \pm 0.09$ \\
PDS 286 & $\leq 0.20$ \\
PDS 37 & $\leq 0.14$ \\
VOS 290 & $0.13 \pm 0.09$ \\
Hen 3-938 & $0.12 \pm 0.09$ \\
VOS 2093 & $0.45 \pm 0.09$ \\
HD 141926 & $\leq 0.13$ \\
Hen 3-1121 & $\leq 0.08$ \\
WRAY 15-1435 & $0.11 \pm 0.08$ \\
Hen 3-1191 & $0.80 \pm 0.26$ \\
V921 Sco & $0.13 \pm 0.07$ \\
MWC 878 & $\leq 0.16$ \\
SAO 185668 & $0.28 \pm 0.07$ \\
MWC 593 & $0.49 \pm 0.06$ \\
HD 313571 & $0.16 \pm 0.05$ \\
VOS 1600 & $0.12 \pm 0.09$ \\
VOS 1034 & $0.10 \pm 0.08$ \\
MWC 297 & $0.32 \pm 0.08$ \\
V431 Sct & $\leq 0.13$ \\
VOS 1342 & $\leq 0.17$ \\
VOS 125 & $0.10 \pm 0.09$ \\

\bottomrule
\end{tabular}
\end{table}

\section{Analysis and discussion}
\label{sec:analysis}

In the following sections, we assess whether different diagnostics derived from the previous results are more naturally explained within the framework of MA or by alternative scenarios involving compact inner gaseous structures extending close to the stellar surface.
No individual observable considered in this work uniquely determines the accretion mechanism operating in MYSOs, but the combination of all diagnostics analyzed next will allow us to provide a coherent accretion picture consistent with observations.

\subsection{Origin of emission line widths}
\label{sec:emission lines}

Emission lines can broaden due to several physical mechanisms, most notably the velocity of the gas producing them. In general, broader and narrower components of the lines are associated with gas moving faster or slower, respectively. In order to test the origin of the hydrogen recombination lines observed in our sample, here we follow the analysis in terms of FWHM diagrams fully described in \citet{Rogers_FWHM}. These diagrams plot the FWHM of hydrogen transitions as a function of wavelength, which can be associated with either inflowing or outflowing processes depending on the observed pattern for each star.

\begin{figure}[h] 
\centering
\includegraphics[width=\columnwidth]{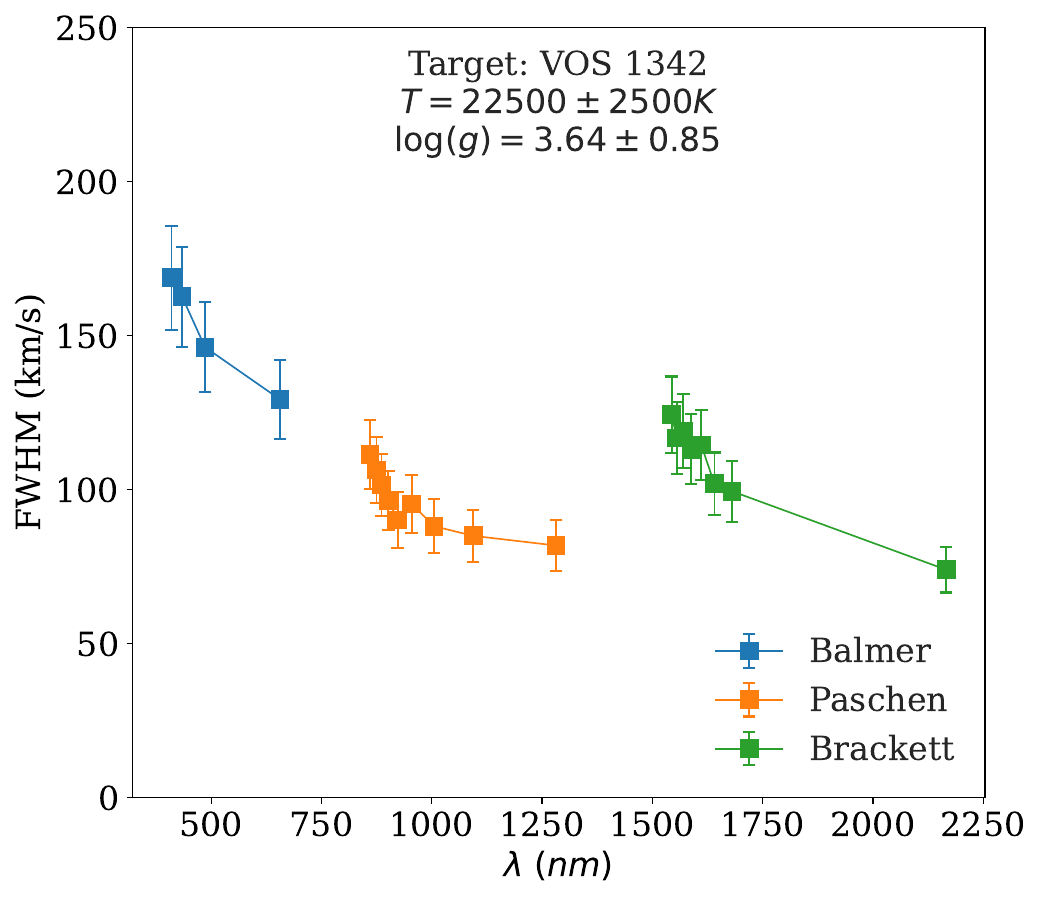}
\caption{Measured FWHM for the target VOS 1342. Balmer, Paschen and Brackett series are represented in blue, orange, and green, respectively, with different transitions within each series indicated by filled squares with error bars.}
\label{fig:fwhm}
\end{figure}

Figure \ref{fig:FWHM_full} shows the FWHM diagrams for all stars in the sample, including the Balmer, Paschen, and Brackett series covered by X-Shooter. The corresponding ground energy levels are n$_g$ = 2, 3, and 4, and the upper level of each transition, n$_u$, increases as the wavelength decreases. Figure \ref{fig:fwhm} shows the case of VOS 1342 illustrating the typical behavior observed in our sample, where the higher-excitation lines within a given series are systematically broader than those of lower excitation. Following \citet{Rogers_FWHM}, this pattern is generally inconsistent with the presence of strong outflows or winds. Under the wind or outflow scenario the gas accelerates as it moves away from the central star. In this case, we should observe that the higher-excitation lines -- associated with higher temperatures closer to the star -- should move slower, and thus show smaller FWHMs, than the lower-excitation lines (see Fig. 7 in \citet{Rogers_FWHM} for an example illustrating this behavior). The observed trend in our sample is the opposite, with higher-excitation lines showing larger FWHMs. Therefore, the observed pattern within each series is more consistent with accelerated infalling flow and ongoing accretion, where the hotter gas closer to the star is also the one that moves faster. 

The fact that the Balmer series shows larger FWHMs than the Paschen and Brackett series in many stars of the sample may not solely reflect kinematic differences, but can be significantly influenced by their higher optical depths and additional broadening mechanisms. In particular, Balmer transitions are more strongly affected by Stark broadening at high electron densities and by radiative transfer effects due to their large line opacities, which can lead to profile broadening through multiple scattering and the integration of emission over a wider range of physical conditions \citep[e.g.,][]{Kwan_2011,Tambovtseva14}.  As a consequence, the behavior of some Balmer lines shown in Fig. \ref{fig:FWHM_full} should be interpreted with caution. In turn, IR hydrogen lines, being less affected by the previous effects, are expected to provide a more reliable tracer of the intrinsic kinematics of the emitting gas.
In summary, in this section we have found that the patterns shown by the FWHMs of the \ion{H}{I} transitions, especially beyond the Balmer series, are broadly compatible with an infall scenario.

\subsection{Origin of emission line velocities}
\label{sec:line velocities}

We further investigated whether the origin of the emission lines are consistent with emission arising from a hot rotating disk very close to the central stars. For this purpose, we focused on the \ion{Ca}{II} $\lambda8498$ emission line. This is considered a tracer of the hot circumstellar gas very close to the star, since it originates under the high-density conditions characteristic of the inner circumstellar environment \citep{Hamann92,Kwan_2011}. In addition, the \ion{Ca}{II} $\lambda8498$ emission line tends to show a DP profile in most stars of the sample (Table \ref{tab:line_estadistica}), indicative of Keplerian rotation. We measured the full widths (FWs) of the  \ion{Ca}{II} $\lambda8498$ emission line following the same procedure adopted for the FWHMs of the hydrogen emission lines (Sect. \ref{sec:widths_Ls}), assuming the same $10\%$ uncertainty. The half full width (1/2FW) provides an estimate of the maximum velocity of the gas. In this framework, broader \ion{Ca}{II} $\lambda8498$ emission lines are expected to probe higher projected velocities within the emitting region, which should be located closer to the star assuming Keplerian rotation.

On the other hand, we derived for each star the expected disk velocity under such a Keplerian pattern,

\begin{equation}
     v_{\rm kep} = \sqrt{\frac{G\,M_{*}}{R}} \  \sin i
     \label{eq:vkep}
,\end{equation}

\noindent where $G$ is the gravitational constant, $R$ the distance from the center of the star to a given point in the disk, and $i$ the angle between the normal to the disk plane and the line of sight. As the value of $i$ is unknown for the stars in our sample, we derived the Keplerian velocity of each star through a Monte Carlo approach. For each object, we generated $10^{6}$ samples of the Keplerian velocity by randomly drawing $M_*$, $R$, and $i$. The stellar masses were drawn from gaussian distributions centered on the $M_*$ values in Table \ref{tab:propiedades_estelares}, with standard deviations given by their corresponding uncertainties. Similarly, $R$ was sampled from a gaussian distribution centered at $R_{i}=2.5 R_*$, with the uncertainty propagated from that of the stellar radius. We adopted $R_{i}=2.5 R_*$, as this is the commonly adopted magnetospheric truncation radius in Herbig stars \citep{Muzerolle_2004,Mendigutia_2011,Fairlamb_2015}, which is smaller than the typical 5$R_{*}$ in CTTS \citep{Bouvier07, Bouvier20,Gravity23}. Finally, $i$ was sampled assuming random orientations, following the probability distribution $p(i) \propto \sin(i)$, with inclination angles ranging from $0^{\circ}$ (face-on) to $90^{\circ}$ (edge-on). The final Keplerian velocity adopted for each star corresponds to the average of the resulting velocity distribution, while the uncertainties were estimated from the 15th and 85th percentiles.

\begin{figure}[h] 
\centering
\includegraphics[width=\columnwidth]{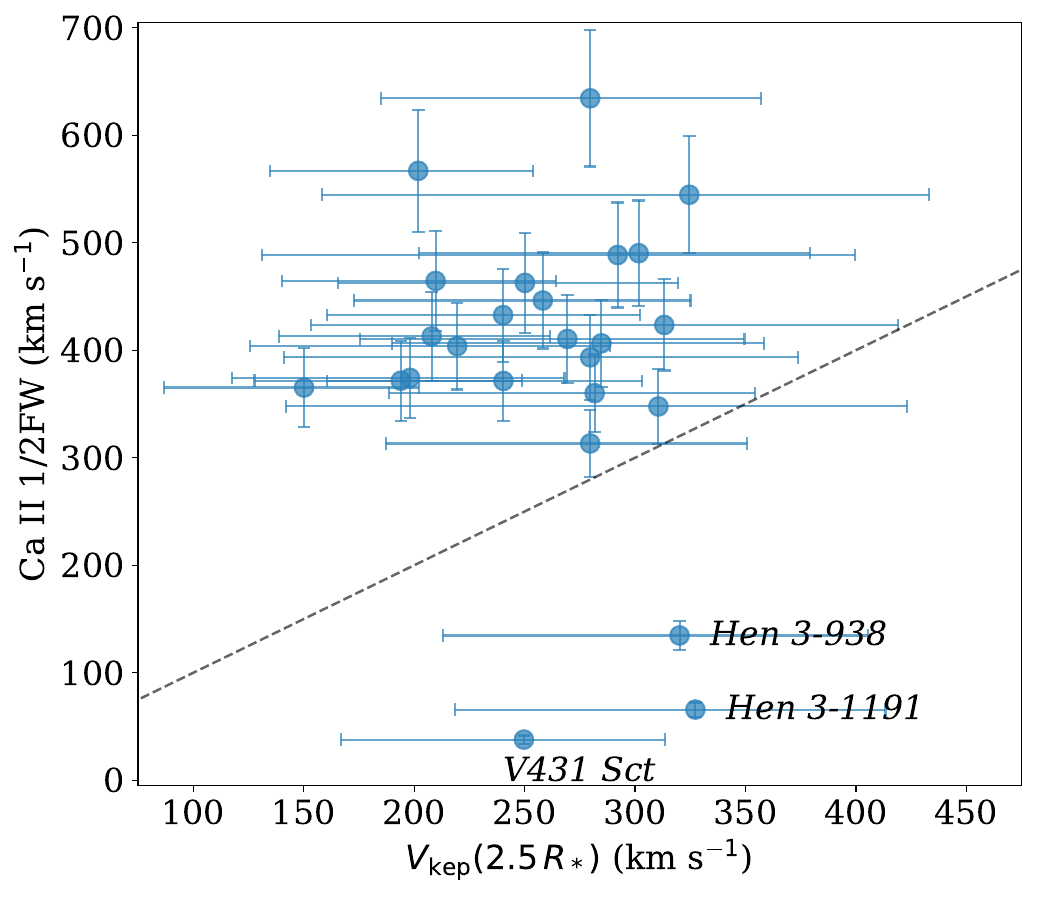}
\caption{Velocities inferred from the \ion{Ca}{II} $\lambda8498$ emission line (i.e., half the FW measurements) versus the Keplerian velocities derived for each star in the sample assuming a characteristic radius of $2.5R_*$. The dashed line indicates the 1:1 relation.}
\label{fig:v_vkep}
\end{figure}

Figure \ref{fig:v_vkep} shows the comparison between the 1/2FW values measured for each star in the sample showing the \ion{Ca}{II} $\lambda8498$ emission and the corresponding Keplerian velocities at the disk truncation radius derived from equation \ref{eq:vkep}. For most stars the velocity derived from the emission line exceeds the Keplerian velocity at $2.5R_{*}$. This result indicates that there is hot gas located at smaller distances from the star, where higher rotational velocities are expected. Sources Hen 3-938, Hen 3-1191, and V431 Sct deviate from the general trend by showing \ion{Ca}{II} velocities significantly lower than the corresponding Keplerian velocities. The line emission of these stars could originate at distances further than 2.5$R_*$, where the Keplerian velocity is expected to be lower. Alternatively, these stars could still be compatible with a narrow emitting region similar to the rest of the sample if their orientation is close to face-on, given that their rotational velocities would be significantly higher than their projections to the line of sight.

Although our previous analysis was based on the 2.5$R_* $ truncation radius typical of Herbig stars, the comparison with Keplerian velocities at different radii is straightforward based on Eq. \ref{eq:vkep}. In particular, the comparison with a Keplerian velocity at a distance $R'$ from the star requires that the x-values in Fig. \ref{fig:v_vkep} are displaced by a factor (2.5/$R'$)$^{1/2}$. Considering the error bars, most sources in the sample still show \ion{Ca}{II} velocities exceeding Keplerian values at $\leq$ 1.5 $R_{*}$, indicating that the trend remains for very compact emitting regions.

In summary, in this section we have found evidence indicating that for most stars in our sample there is gas rotating at velocities significantly faster than predicted by Keplerian rotation at 2.5R$_*$. The detection of such gas well inside the canonical disk truncation radius for Herbig stars suggests that in MYSOs the gas disk extends much closer to the stellar surface than expected from the MA paradigm, pointing to a scenario more consistent with BL.

\subsection{Origin of emission line ratios}

\begin{figure}[h] 
\centering
\includegraphics[width=\columnwidth,trim=0.2cm 0.0cm 0.0cm 0.0cm,clip]{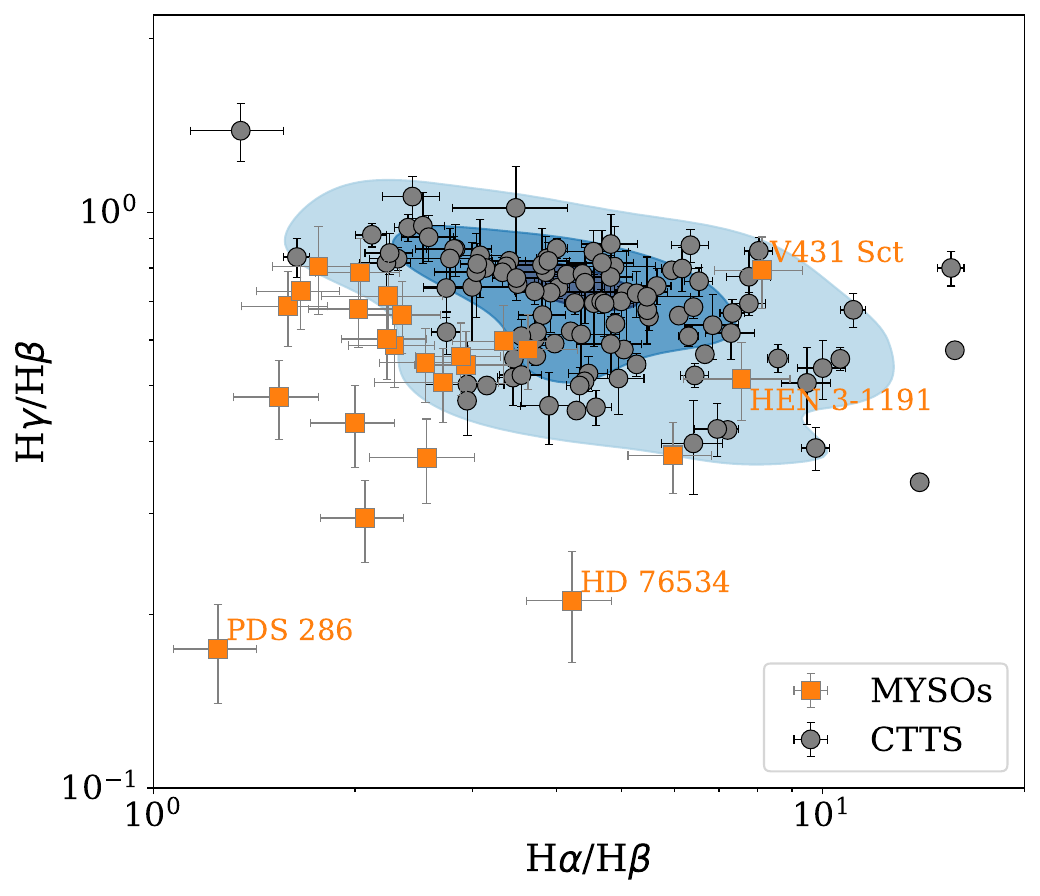}
\caption{Measured Balmer decrements for the MYSO sample (orange), together with those obtained for the CTT sample in \citet{Patino26} (gray). The contours represent the density distribution of the CTTS data points. The shaded blue regions correspond to the $50\%$, and $90\%$ density percentiles of the CTTS distribution, shown from the darkest to the lightest shade, respectively. }
\label{fig:ratios_balmer}
\end{figure}

Figure \ref{fig:ratios_balmer} shows the Balmer decrement in terms of the H$\alpha$/H$\beta$ and H$\gamma$/H$\beta$ flux ratios for the sample. For comparison, the Balmer decrement of a representative sample of CTTS is overplotted, their locus being compatible with the emission lines emerging from axisymmetric MA flows \citep{Patino26}.

The location of the MYSOs in the Balmer decrement diagram reveals a systematic offset with respect to the locus occupied by the CTTS. Case B recombination assumes that the Lyman lines are optically thick while the Balmer lines remain optically thin. Under these conditions, which are typically met in relatively low-density ionized gas, the expected hydrogen line ratios are H$\alpha$/H$\beta \sim 2.8$ and H$\gamma$/H$\beta \sim 0.45$ \citep[e.g.,][]{Osterbrock06}. While a fraction of the MYSOs cluster around these Case B values, most display H$\gamma$/H$\beta$ ratios comparable to those of CTTS but systematically lower H$\alpha$/H$\beta$ ratios. This selective reduction of H$\alpha$/H$\beta$ cannot be explained by deficiencies in the extinction correction, as reddening would shift the data toward the bottom right region of Fig. \ref{fig:ratios_balmer}. Instead, the location of such MYSOs points to a regime where H$\alpha$ is affected by optical depth and collisional processes. In such conditions, the line becomes partially thermalized and its emissivity deviates from pure recombination predictions, leading to reduced H$\alpha$/H$\beta$ ratios. This behavior is expected in high-density environments where Balmer lines become optically thick and depart from Case B conditions  \citep[e.g.,][]{Drake80,Kwan_2011}. Particularly relevant are the objects showing the lowest H$\alpha$/H$\beta$ ratios and simultaneously low H$\gamma$/H$\beta$, likely requiring substantially denser environments in which collisional excitation and de-excitation significantly modify the hydrogen level populations. Such conditions are difficult to reproduce within MA models developed for low-mass stars, which typically involve lower densities and more stratified excitation structures \citep[e.g.,][]{Muzerolle98,Patino26}.

In summary, while the present data do not uniquely constrain the geometry of the accretion flow, the systematic displacement of most MYSOs with respect to CTTS points to denser and more optically thick emitting regions. For the sources showing the lowest Balmer decrements, these conditions are more naturally achieved in compact regions close to the stellar surface, such as BLs, where high densities and partial thermalization are expected \citep[e.g.,][]{Kley96}. In such stars the observed Balmer decrements provide evidence for a shift away from the lower-density regimes typical of MA in CTTS toward conditions more consistent with BL-like accretion in MYSOs.

\subsection{Origin of emission line profiles}

\begin{figure*}[ht!] 
\centering
\includegraphics[width=\textwidth]{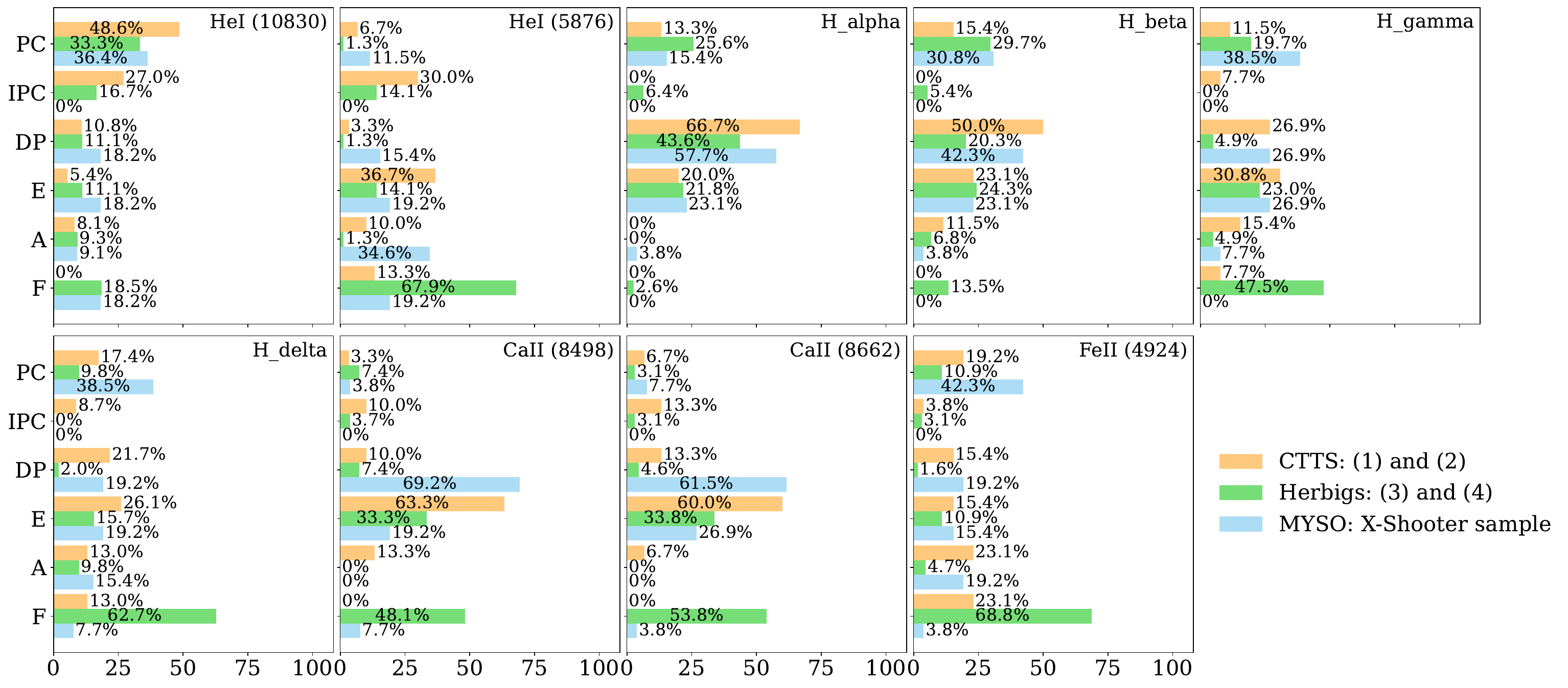}
\caption{Line profile distribution for nine emission lines studied in MYSOs, Herbig stars, and CTTS. References for the CTTS sample are (1) \citet{Cauley_2014} and (2) \citet{Cauley_2015}, while references for the Herbig sample are (3) \citet{Alencar_2000} and (4) \citet{Edwards_2006}. The histograms show the fractions of line profiles classified as PC, IPC, DP, E, A, and F, corresponding to P-Cygni, inverse P-Cygni, double-peaked, emission, absorption, and featureless, respectively. }
\label{fig:histograma_lineas}
\end{figure*}

In order to compare the line profiles derived in this work for the MYSOs (Sect. \ref{subsec:line_profiles}) with those of lower-mass stars, we used the data presented in \citet{Cauley_2014,Cauley_2015} for Herbig stars and in \citet{Alencar_2000} and \citet{Edwards_2006} for CTTS. For a consistent comparison, the emission-line profiles of the CTTS were re-classified using the same scheme as applied here.

Figure \ref{fig:histograma_lineas} shows the distributions of line profiles for the nine emission lines common to all three stellar groups. The vertical axis indicates the profile type, while the horizontal axis gives the percentage of sources exhibiting each profile type within each stellar group. These include transitions of \ion{H}{I}, \ion{He}{I}, \ion{Ca}{II} and \ion{Fe}{II}. The distribution of line profile morphologies shows the following main differences between MYSOs and the rest. First, PC profiles are significantly more frequent in MYSOs only for the H$\gamma$, H$\delta$ and \ion{Fe}{II} transitions. Second, IPC profiles are completely absent in our MYSOs. In addition, MYSOs show a higher fraction of DP profiles in the \ion{Ca}{II} lines compared to lower-mass sources, indicative of inner rotating gas (Sect. \ref{sec:line velocities}).

The most important result concerning accretion is the complete absence of IPC profiles in the entire MYSO sample across all lines. In the MA paradigm, IPC profiles are the unambiguous spectroscopic signature of material falling along magnetic field lines from the inner disk onto the stellar surface \citep[e.g.,][]{Hartmann94}. The funnel flow geometry – infalling gas projected against the stellar photosphere – produces redshifted absorption below the continuum. Therefore, the total lack of such IPC features in MYSOs, regardless of the excitation or ionization potential of the line used, strongly suggests that MA does not operate in these massive objects.

The elevated PC fractions only in H$\gamma$, H$\delta$, and \ion{Fe}{II} $\lambda4924$ cannot be taken as evidence for MA either, because the latter requires simultaneous or separate IPC signatures – which are absent. Instead, these PC profiles most likely trace radiatively driven line winds, a natural outcome of the high luminosity of massive stars \citep[e.g.,][and references therein]{Puls2008}. Such winds do not require a stellar magnetic field and can produce strong blueshifted absorption without any infall counterpart. The fact that the highest PC incidence occurs in low‑ionization species (\ion{Fe}{II}) and in higher Balmer lines suggests a dense, partially neutral outflow component, possibly originating from the disk surface \citep{Kwan_2011}. We note, however, that the analysis of these and other emission lines potentially tracing outflows (e.g., [\ion{O}{i}] transitions) is beyond the scope of this paper.
Based on the statistical analysis of line profiles we conclude that while MYSOs can drive powerful outflows, the accretion process itself is not consistent with the properties of MA as seen in lower-mass stars.

\subsection{Origin of continuum Balmer excesses}

In order to test whether the MA scenario is capable of reproducing the observed Balmer excesses (Sect. \ref{sect:Balmer excess}), we employed the MA shock model fully described in \citet{Mendigutia_2011} and summarized next. In this model, the total flux per wavelength unit emerging from the star is
\begin{equation}
\label{Eq:totflux}
F_{\lambda} = fF_{\lambda}^{col} + (1 - f)F_{\lambda}^{phot}
,\end{equation}
with $f$ the filling factor reflecting the fraction of the stellar surface covered by the accretion columns, $F$$_{\lambda}^{phot}$ the flux from the photosphere, and $F$$_{\lambda}^{col}$ the flux from the accretion columns. $F$$_{\lambda}^{phot}$ is represented by Kurucz models corresponding to each star (Sect. \ref{sec:widths_Ls}). Thus, in order to model the Balmer excesses, $f$ and $F_{\lambda}^{col}$ must be determined. These depend on the inward flux of energy carried by the accretion columns, $\cal F$, the disk truncation radius, $R_i$, and the mass accretion rate, $\dot{M}_{\rm acc}$. Particularly relevant for our analysis below is the value of $f$, which is derived following the expression from \citet{Mendigutia_2011}:

\begin{equation}
    \label{Eq:ff_formula}
    f = (1-\frac{R_*}{R_i})\frac{GM_*\dot{M}_{acc}}{4 \pi R^{3}_* \cal {F} }
.\end{equation}

\begin{figure} 
\centering

\includegraphics[width=\columnwidth]{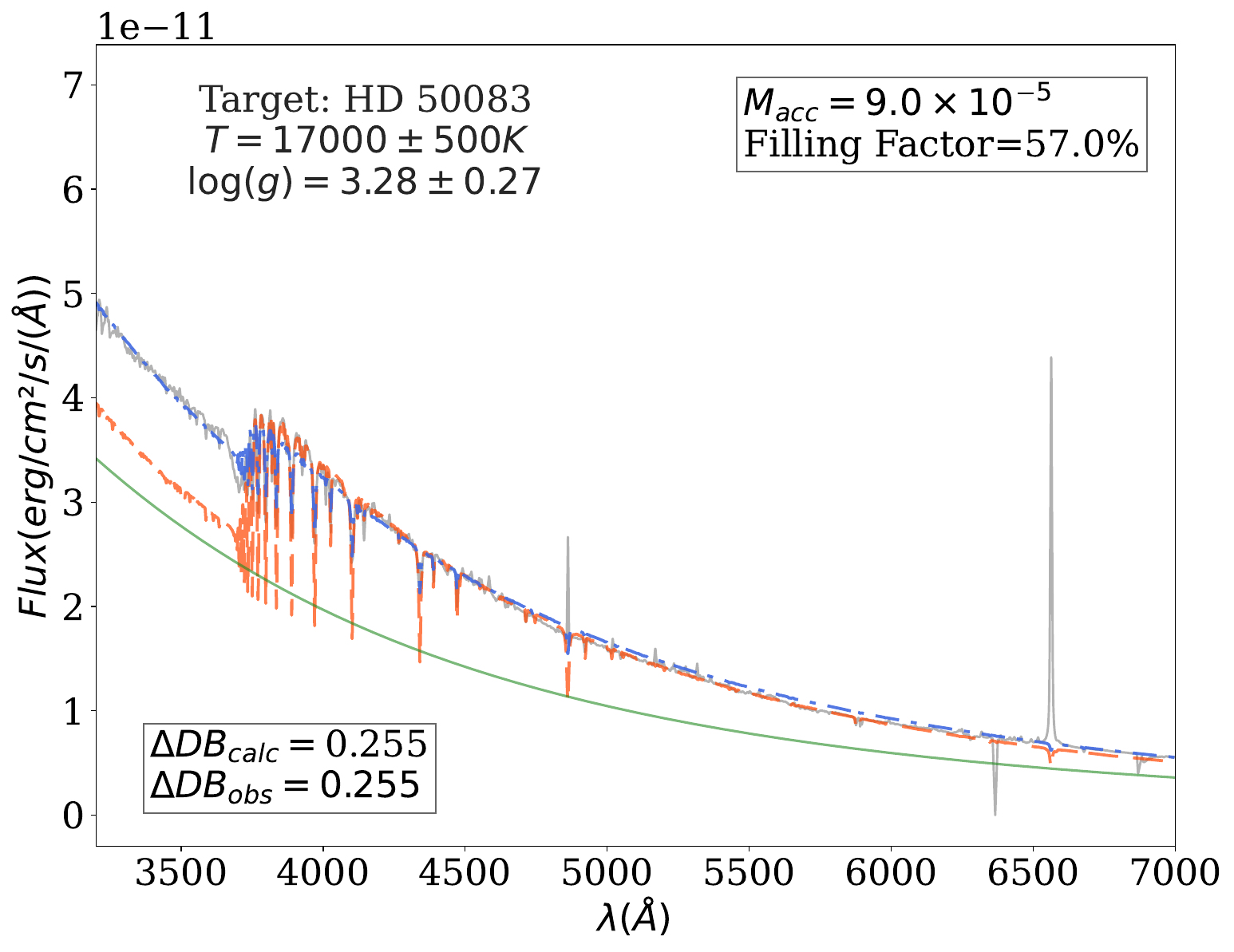}
\caption{Fitting of HD 50083 with the MA shock model. The observed, dereddened spectrum is shown in gray, while the photospheric model ($F_{\lambda}^{phot}$ in Eq. \ref{Eq:totflux}) is represented in orange. The green line shows the contribution from accretion ($fF_{\lambda}^{col}$) and the blue line corresponds to the total resulting emission ($F_{\lambda}$). The relevant stellar parameters, the calculated and observed Balmer excesses, and the inferred values of $\dot{M}_{\rm acc}$ and $f$ are also displayed.}
\label{fig:fit_mac}
\end{figure}

Therefore, once $\cal F$ and $R_i$ are fixed, $f$ is set by $\dot{M}_{\rm acc}$. We initially adopted the typical values for Herbig stars ($\cal F$ = 10$^{12}$ erg cm$^{-2}$s$^{-1}$, $R_i = 2.5R_{*}$), varying $\dot{M}_{\rm acc}$ until the modeled excesses fitted the observed ones. Fig. \ref{fig:fit_mac} shows a representative fit for one star in our sample.

Within this framework, the derived accretion luminosities and mass accretion rates for our sample are roughly consistent with the numbers expected from extrapolation of the empirical calibrations with emission line luminosities, stellar luminosities and masses derived for lower-mass stars \citep{Alcala_2017,Fairlamb_2017,Fiorellino2025}, considering that the previous calibrations and trends show strong scatter. Nevertheless, such correlations are probably not valid for MYSOs. The reason is that all previous calibrations are based on MA and, as we argue next, accretion rates inferred from MA shock models are generally not physically consistent for massive stars.

\begin{figure} 
\centering
\includegraphics[width=\columnwidth]{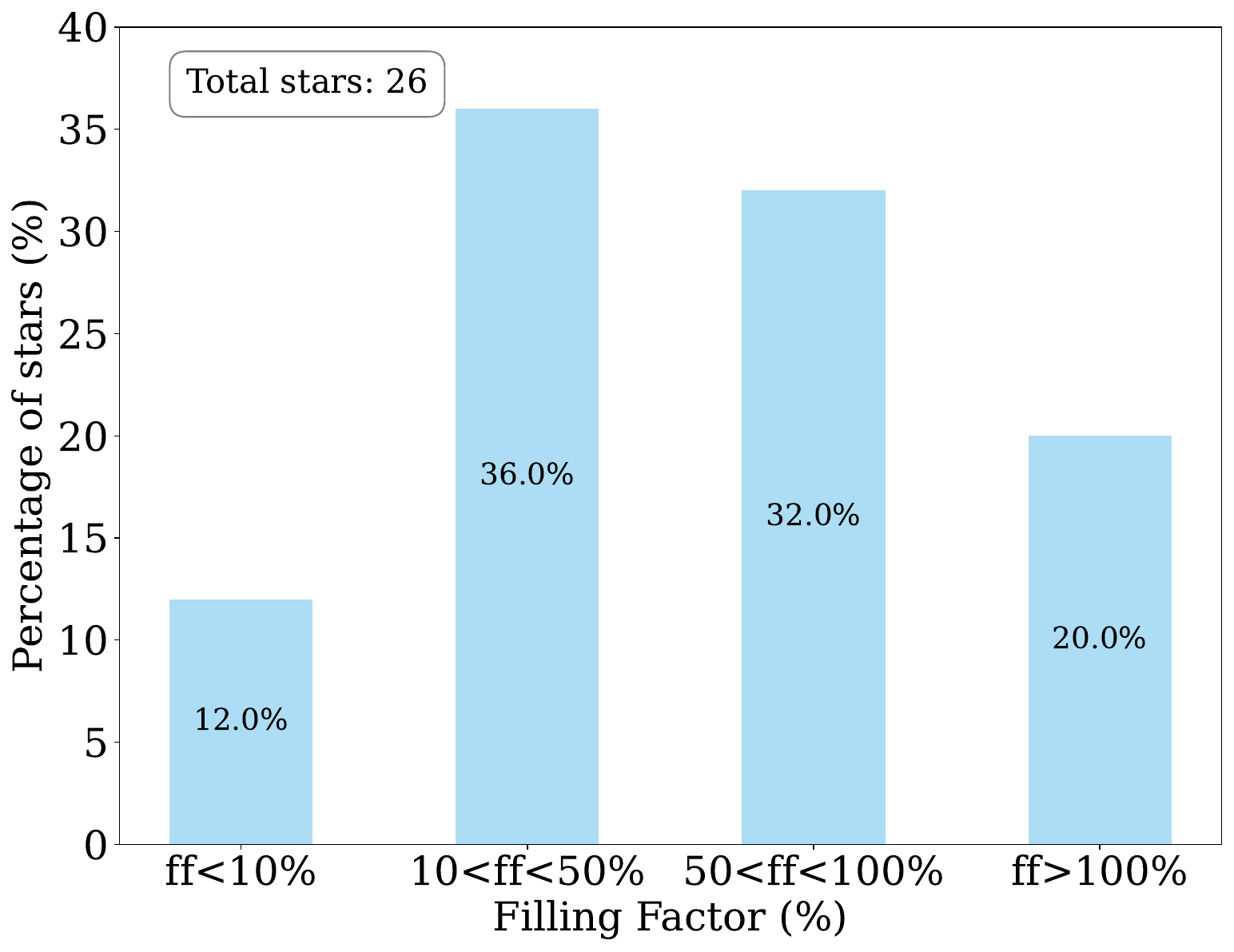}
\caption{Distribution of filling factors obtained for our sample of 26 stars after fitting the observed Balmer excess using the MA shock model.}
\label{fig:histograma_ffactor}
\end{figure}

Figure \ref{fig:histograma_ffactor} shows the distribution of filling factors inferred for the stars in the sample. The filling factors obtained for the vast majority of them are significantly higher than expected for stars accreting through MA. According to this scenario, filling factors are expected to be below 10$\%$ \citep{Calvet_1998,Zhu_fillingfactor}. Only three stars in our sample satisfy this condition: PDS 27, PDS 37, and MWC 878. In all three cases, the measured Balmer excess is negligible according to uncertainties. For the remaining stars in the sample, the derived filling factors are well above the 10$\%$ limit. Figure \ref{fig:histograma_ffactor} shows that half of the sample requires filling factors above $50\%$, and for 20 $\%$ of the sources the filling factor is $\geq$ 100$\%$. This would lead to the impossible situation in which the infalling material should cover more than the entire stellar surface.

The physically unrealistic filling factors remain similar when $\cal F$ is varied within the expected range \citep[10$^{10}$ -- 10$^{12}$ erg cm$^{-2}$ s$^{-1}$; e.g.,][and references therein]{Mendigutia_2011,Ingleby13,Pittman2022} or if R$_i$ changes under meaningful constraints. For instance, we carried out the fitting procedure adopting a smaller truncation radius of $R_{i}=1.5R_*$, which would be expected for sources with weaker magnetic fields and higher accretion rates than Herbig stars \citep{Koenigl_91}. In this case, reproducing the observed Balmer excesses requires slightly higher accretion rates but the derived filling factors typically vary by less than $1\%$ of the values obtained from the $R_{i}=2.5R_*$ case. Alternatively, given that $f$ depends on 1/$R_i$ (Eq. \ref{Eq:ff_formula}), smaller filling factors could only be obtained for large magnetospheres when the disk truncates at very long distances from the stellar surface. However, large truncation radii result from large magnetic fields and small accretion rates that are not expected in MYSOs, and contradict our previous results on the very compact line emitting regions (Sect. \ref{sec:line velocities}). Therefore, modifying the truncation radius does not provide a viable solution for MYSOs, as the resulting filling factors remain inconsistent with the expectations from the MA scenario.

Previous works have discarded MA working in several Herbig
stars -especially those with the earliest spectral types- because of unrealistically high filling factors required to reproduce their Balmer excesses \citep{Mendigutia_2011,Fairlamb_2015}. For the same reason, we conclude that MA shock models are not appropriate to understand accretion in MYSOs and thus do not provide reliable accretion rates.

\section{Summary and conclusions}
\label{sec:conclusions}

We conducted a comprehensive analysis of a sample of 26 MYSOs ($>$ 8 -- 44 M$_{\odot}$, $<$ 1 Myr) based on their X-Shooter spectra. Our analysis leverages the fact that this sample is bright enough and has a sufficiently low extinction to be observed in the optical and the near-UV, which makes it ideal to test the mechanism dominating accretion in young high-mass stars. Without neglecting the role that winds and outflows play in our sources, in this paper we have focused on exploring whether the MA scenario valid for low-mass stars can be extended to the high-mass regime. Our main results and conclusions are the following.

\begin{itemize}
    \item We studied the main emission lines in the near-UV, optical, and near-IR spectral range covered by X-Shooter, including the Balmer, Paschen, and Brackett series, as well as transitions of other elements such as Ca, N, O, Mg, and Fe. We classified the line-profile morphologies and derived line widths, fluxes, and luminosities. The results are made available to the astronomical community as a valuable X-Shooter spectroscopic legacy dataset on massive young stellar objects (tables and spectra in Appendices  \ref{sec:appendix_2} and \ref{sec:appendix_3}). 
    \item We measured the continuum excesses over the photospheric emission, which are apparent in the Balmer region of the spectra for the majority of the stars in the sample. Such excesses are similar to the ones observed in lower-mass forming stars and are commonly associated with accretion.
    \item The analysis of \ion{H}{i} line widths reveals a systematic increase in line broadening toward higher-excitation transitions, consistent with the presence of infalling material and accretion-related emission. Furthermore, the widths of the \ion{Ca}{II} emission line are compatible with the presence of gas at compact regions very close to the stellar surfaces, well below the typical disk truncation radius of lower-mass sources in the context of MA.
    \item Balmer line ratios exhibit a systematic offset relative to the CTTS sample, suggesting that the emitting regions in MYSOs are denser and more optically thick.
    \item We carried out a comparative analysis between line profile statistics in our sample and in lower-mass sources. The most striking result is that the MYSOs in our sample are the only stars that do not show any inverse P-Cygni profile, which is a main indicator of MA operating in lower-mass sources.
    \item The Balmer excesses observed in MYSOs cannot be reproduced from a MA shock model under reasonable filling factors, sharply contrasting with previous works focused on lower-mass stars. We find that accretion shocks should unrealistically cover more than 10$\%$ of the stellar surface for $\sim$ 90 $\%$ of our sample, reaching values $>$ 50 -- 100 $\%$ in roughly half of the sample.
\end{itemize}

Overall, the different diagnostics consistently disfavor MA in MYSOs. A major consequence is that current empirical calibrations relating accretion and line luminosities of lower-mass stars cannot be immediately extrapolated to infer accretion rates for the high-mass regime. In contrast, our results suggesting the presence of optically thick gas in Keplerian rotation and virtually reaching the stellar surfaces of MYSOs can be naturally explained by the alternative BL scenario or by hybrid accretion regimes that do not invoke the presence of strong magnetic fields \citep[e.g.,][]{Takasao18}. The potential of the BL paradigm to reproduce Balmer excesses and infer mass accretion rates and empirical calibrations valid for the high-mass regime will be investigated in a subsequent paper (Fullana-García et al., in prep.).

\section*{Data availability}
The complete versions of Tables \ref{tab:line_estadistica}, \ref{tab:line_profile_characterization}, \ref{tab:EW_corr}, \ref{tab:flux}, \ref{tab:luminosidad} and \ref{tab:fwhm} are available at Zenodo (\url{https://doi.org/10.5281/zenodo.24500185}). The raw X-Shooter spectra are publicly available from the ESO Science Archive Facility (\url{https://archive.eso.org}) under the program IDs listed in Table \ref{tab:observaciones}.

\begin{acknowledgements}
We thank the referee, Dr. Fabrizio Massi, for a thorough and constructive review of the manuscript. We also thank Naiara Patiño for providing the data of Figure \ref{fig:ratios_balmer} \citep{Patino26}.
We acknowledge C. Manara for his helpful discussions and constructive comments that helped improve this work. We are grateful to D. Baade and J. Alfonso-Garzón for sharing their expertise on classical Be stars and helping us distinguish them from our targets. We also thank S. Ramsay for her guidance in working with KMOS data. We acknowledge the ESO Early-Career Scientific Visitor Programme for supporting L. Fullana-García’s three-month research visit to ESO Garching, during which the KMOS data were analyzed.

This project is funded by grants PID2022-138366NA-I00 (L.F.G, I.M., G.M.) and PID2021-127289-NB-I00 (B.M.) by the Spanish Ministry of Science and Innovation/State Agency of Research MCIN/AEI/10.13039/501100011033 and by the European Union.

E.F. has received funding from the European Research Council (ERC) via the ERC Synergy Grant ECOGAL (grant 855130). Views and opinions expressed are however those of the author(s) only and do not necessarily reflect those of the European Union or the European Research Council Executive Agency. Neither the European Union nor the granting authority can be held responsible for them.

R.F. acknowledges support from the grant PID2023-146295NB-I00, and from the Severo Ochoa grant CEX2021-001131-S funded by MCIN/AEI/ 10.13039/501100011033 and by ``European Union NextGenerationEU/PRTR''.

Based on data obtained from the ESO Science Archive Facility with DOIs:  https://doi.eso.org/10.18727/archive/71 and  https://doi.eso.org/10.18727/archive/38.
\end{acknowledgements}

\bibliographystyle{aa}
\bibliography{refs}

\clearpage

\begin{appendix}
\section{Notes on sample stars}
\label{sec:appendix_1}
\setlength{\parskip}{0pt}

\begin{strip} 
\centering
\vspace{-0.6cm}
\includegraphics[trim=6cm 0cm 6cm 0cm, clip,width=\textwidth]{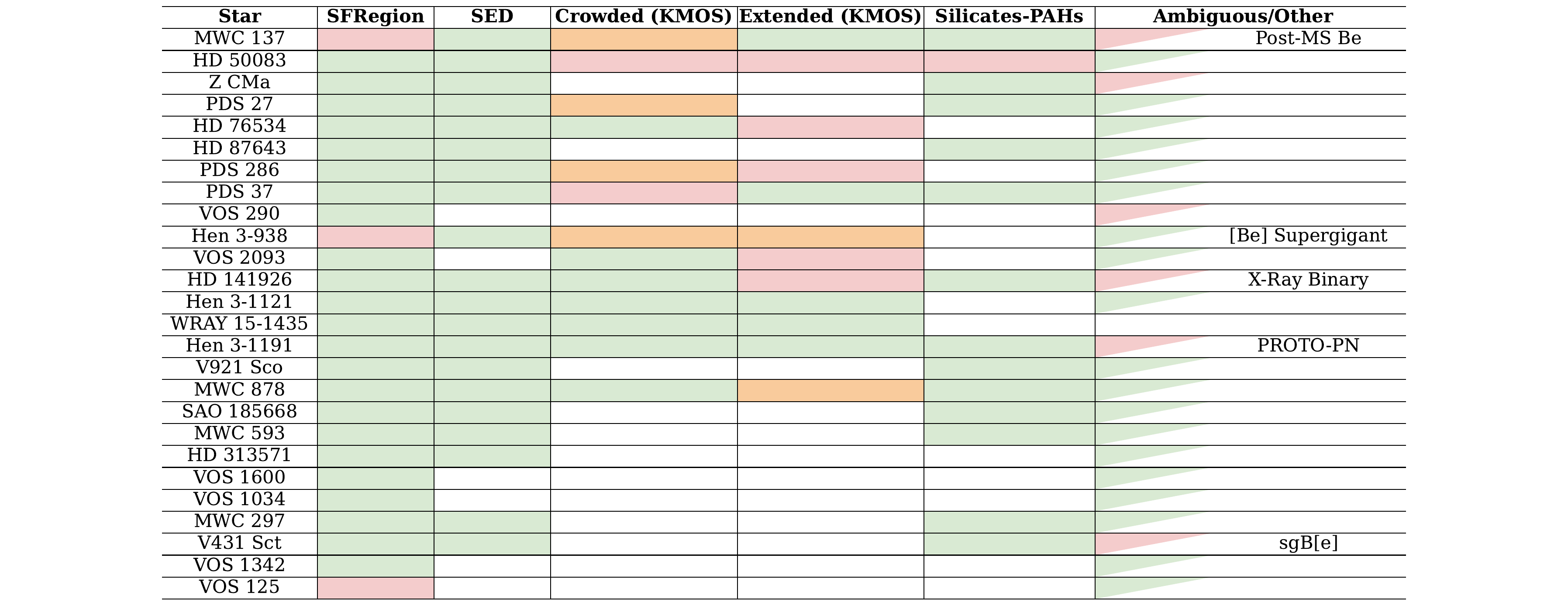}
\vspace{-0.5cm}
\captionof{figure}{Summary of the properties for the targets in our sample. Green symbols indicate the presence of features commonly associated with young stars, orange symbols denote inconclusive or uncertain results, and red symbols indicate that such features are not detected. The cells remain white when there is no data for that property. The last column only refers to the stars for which the young nature remains ambiguous and lists alternative classifications from the literature.} 
\label{fig:tabla}
\vspace{-0.4cm} 
\end{strip}

In this appendix, we discuss each target in the sample in the context of its evolutionary stage, with the aim of further assessing the evidence supporting its classification as a young stellar object, on top of the spectral diagnostics already provided in this work. The criteria considered in this analysis are summarized in Fig. \ref{fig:tabla} and described below. In all cases, green/red cells indicate the presence/absence of features commonly associated with young stars, orange cells denote inconclusive or uncertain results, and white cells the lack of data.

The second column indicates whether the source is located in the vicinity of a star-forming region (SFR), based on the OB star map of \citet{OB_catalogue}. The third column summarizes the IR excess inferred from the spectral energy distributions (SEDs) presented by \citet{Guzman_2021}. The fourth and fifth columns are completed using the available data of KMOS observations from the \textit{112.261Z} proposal (PI: M. Vioque). These columns indicate whether the sources are located in a populated environment and whether they show extended emission. The sixth column reports the presence of the silicate feature, which provides evidence for circumstellar dust. Finally, the last column refers only to those sources for which the young nature remains ambiguous, listing alternative classifications reported in the literature.

Below, we summarize the properties of the sample stars, focusing primarily on their multiplicity and evolutionary classifications reported in the literature beyond the papers used for their selection \citep[][see Sec. \ref{sec:sample}]{Vioque_2018,Guzman_2021,Vioque_2022}.

MWC 137: This source has been classified both as a MYSO and as an evolved star in several studies over the years \citep{Mehner_2016}, with recent pulsation and wind analyses pointing toward a post-MS status rather than PMS \citep{Kraus_2021}. It also presents a jet and a circumstellar disk \citep{Mehner_2016,Kraus_2017}, features commonly associated with a young evolutionary stage. We find this source to be located relatively far from any SFR, which could support an evolved interpretation. However, all other indicators are consistent with the possibility that the object is a massive young stellar object. The source also has multiple companions \citep{Kraus_2017}, although none of them are sufficiently close to fall within the $0.5"$ X-Shooter slit.

HD 50083: This source has been classified as a young star in several studies \citep[e.g.,][]{Alecian_2013}. \citet{Diaz_fraile_2014} suggested that it could be a $\beta$ Cephei pulsator, although additional observations were required to confirm this hypothesis. More recently, \citet{Marton_2023} confirmed its young stellar object (YSO) status based on Gaia DR3 data, further supporting its classification as a young star.

Z CMa: This source is a well-known binary system composed of a young star and an FU Ori companion \citep[e.g.,][]{ZCMa_1,ZCMa_2}. Although all the indicators are consistent with the young and actively accreting nature of the system, the companion is located at a very small angular separation of only $0.1"$. As a result, part of the observed spectrum is likely contaminated by the FU Ori component.

PDS 27: This source is consistently classified as a young star \citep[e.g.,][]{Grant_2022,Shenton_2024} and is included in the confirmation catalog of \citet{Marton_2023}. It has also been the subject of dedicated studies \citep{pds27_pds37_2,pds37_pds27}, with no alternative classification reported. A companion with an estimated mass of $0.6$--$1.7\,M_{\odot}$ is located at 12 mas \citep{pds37_pds27}.

HD 76534: It has been the subject of a dedicated study in \citet{Patel2017}, who consider this source a YSO along with others like \citet{Brittain_2016,Marton_2023,Thomas_2023,Cody_2025,Akhila_2025}.

HD 87643: This source was classified as an evolved supergiant by \citet{HD87643_evolve}, whereas \citet{Anna_2019} argued that the high H I column density is inconsistent with such a classification and instead favored a YSO nature. It has since been treated as such in several studies \citep[e.g.,][]{Parthasarathy_2021,Evans_2022}. It is also included as a young object in both \citet{Marton_2023} and \citet{Cody_2025}. This star has a companion at a projected distance smaller than $0.5^ {\prime\prime}$ with mass between $1-5 M_{\odot}$ \citep{HD_87643}.

PDS 286: Identified as a young forming star in several works, including \citet{Chen_2016} and \citet{Grant_2022}, it is also listed with the same classification in \citet{Marton_2023} and \citet{Cody_2025}, with no other classification reported in the literature. \looseness=-1

PDS 37: This star has been reported as a young star in multiple studies, including \citet{Marton_2023} and \citet{Cody_2025}, it has also been analyzed in dedicated works \citep{pds27_pds37_2, pds37_pds27}, without alternative classifications. \citet{Hema_2024} further investigated it and reported no X-ray emission. This star has a companion with mass around $0.6-1.7 M_{\odot}$ located at 22-28 mas \citep{pds37_pds27}.

VOS 290: Also referred to as WRAY 15-821, this source has been classified as a Herbig Ae/Be star in \citet{Cody_2025}. Our analysis likewise finds no evidence supporting an evolved nature, and all available indicators are consistent with a YSO classification. \looseness=-1

Hen 3-938: \citet{Miroshnichenko_1999} suggested that the source could be a [Be] supergiant, a scenario also considered by \citet{Condori_2019}. However, the latter found variability in the line intensities not commonly observed in this type of stars, while finding no evidence of a companion, which did not allow them to rule out the pre-MS scenario previously proposed, for example, by \citet{Vieira_2011}. This source has been commonly classified as a young star in more recent works, including, for example, \citet{Marton_2023} and \citet{Cody_2025}. Nevertheless, in our analysis Hen 3-938 appears to be an outlier concerning the inner gas velocity, which does not allow us to fully support its PMS nature. \looseness=-1

VOS 2093: Also known as WRAY 15-1157, this source is included in the catalog of Herbig Ae/Be presented by \citet{Vioque_2022}, but no follow-up is available on this source, to our knowledge. \looseness=-1

HD 141926: This source is included as a young star in the catalog of \citet{Marton_2023} and was also treated as such by \citet{Grant_2022}. However, it has additionally been identified as a high-mass X-ray binary in \citet{Neumann_2023}.

Hen 3-1121: This source has been classified as a young star since 1994 \citep{Hen_31121}. Its classification was later confirmed by \citet{Carmona_2010}, and it is also listed as such in \citet{Marton_2023}. \looseness=-1

WRAY 15-1435: This source has been reported as a young star in several works \citep[e.g.,][]{Carmona_2010, Marton_2023, Cody_2025}, with no alternative classifications found in the literature. \looseness=-1

Hen 3-1191: This source is commonly classified as a young star. \citet{Hen_31191} carried out a dedicated study showing that its observed properties are consistent with both a Herbig Ae/Be and a proto-planetary nebula (proto-PN) interpretation. In our analysis, the only indicator inconsistent with a YSO classification is the measured gas velocity, which is lower than the expected Keplerian velocity but could be explained by a lower inclination angle. All other indicators support its classification as a YSO. \looseness=-1

V921 Sco: Initially classified as a Be star \citep{V921sco_be1}, this source was also classified as a Herbig Ae/Be star \citep{V921sco_be2,Habart_2003}. \citet{Kraus_2012} resolved a circumstellar disk around the central binary, whose $2$--$4\ M_{\odot}$ companion lies within $0.5''$ of the primary, and, on much larger scales, detected a cluster of 26 embedded low- and intermediate-mass YSOs within $1'$ of the system, supporting a young evolutionary stage. It is included in the confirmation catalog of \citet{Marton_2023}.

MWC 878: This object has been identified as a YSO in multiple studies \citep[e.g.,][]{Carmona_2010, Marton_2023, Cody_2025}, with no other classifications reported.

SAO 185668: This source is listed as a young star in several works \citep[e.g.,][]{Thomas_2023,sao2}, with no alternative identifications reported in the literature. This source is also included in the \citet{Marton_2023} catalog as a YSO.

MWC 593: This source is classified as a young star by \citet{Carmona_2010} and \citet{Marton_2023}, and no other classifications are reported in the literature.

HD 313571: Although this star does not have a dedicated study, it was confirmed as a YSO by \citet{Carmona_2010}. It is also included in the catalog of \citet{Marton_2023}, with no alternative identification reported in the literature.

VOS 1600: This object is part of the Herbig Ae/Be catalog presented by \citet{Vioque_2022}. The source has been recently considered as a Herbig star in \citet{Wilner_2026}, who observed it with the Submillimeter Array (SMA) at 1.3 mm, resulting in a non-detection that constrains its circumstellar dust disk mass.

VOS 1034: Identified as SS 369, this object is included in the Herbig Ae/Be catalog of \citet{Vioque_2022}. As for VOS 1600 above, the SMA observations by \citet{Wilner_2026} led to a non-detection, but was highlighted for its significant astrometric elongation in Gaia, suggesting a close stellar companion at a separation of $\sim 0.5''$.

MWC 297: This star has consistently been classified as a young object in the literature, with no alternative classifications reported. It has been the subject of several dedicated studies investigating its age, disk properties, and related characteristics \citep[e.g.,][]{Weigelt_2011,Sallum_2021,Sandell_2023}. A low-mass companion has also been detected at $\sim 0.6^ {\prime\prime}$, with an estimated mass of $0.1$--$0.5\,M_\odot$ \citep{Ubeira_2020}. \looseness=-1

V431 Sct: This source has been classified as a young star in several studies over the years, although it was also identified as sgB[e] star by \citet{V431_sct1} and \citet{V431_sct2}. However, neither of these investigations was exclusively dedicated to this source, as the object was analyzed as part of a broader sample. In our analysis, the source exhibits several indicators commonly associated with a YSO, such as the presence of an IR excess in the SED. In addition, the source is located close to a SFR. On the other hand, the UVB spectrum does not show a clear continuum excess, and the source appears as an outlier both in the Balmer line ratios and in the measured velocities. Therefore, the classification of this source should remain ambiguous.

VOS 1342: Corresponding to EM$^*$ LkHA 348, this source appears in the catalog of Herbig Ae/Be compiled by \citet{Vioque_2022}. It was detected at 1.3\,mm with the SMA by \citet{Wilner_2026}, providing a direct measurement of its circumstellar disk properties. These authors also suggested that VOS 1342 is a partially resolved binary system with a companion separation of $\sim$ 0.5", based on Gaia indicators.

VOS 125: Also known as THA 14-26, this source is listed in the catalog of Herbig Ae/Be of \citet{Vioque_2022}. No follow-up is available on this source, to our knowledge.

\clearpage
\onecolumn

\section{Tables}
\label{sec:appendix_2}

\noindent
\textit{Note:} Table \ref{tab:line_estadistica}, \ref{tab:line_profile_characterization},\ref{tab:EW_corr}, \ref{tab:flux}, \ref{tab:luminosidad} and \ref{tab:fwhm} presented in this appendix are excerpts from the full tables. The complete versions are provided as online data.

\begin{table}[h]
    \centering
    
    \fontsize{9pt}{10pt}\selectfont
\renewcommand\arraystretch{1.9}
\renewcommand\tabcolsep{3.7pt}
    \caption{Stellar parameters}
    \label{tab:propiedades_estelares}

    \begin{tabular}{lllcccccc}

    \hline\hline
       Name & RA  & Dec  & $M_{*}$ & $T$ & $R$ & $\log(L)$ & $A_v$ & D \\
        & (h:m:s)& (deg:min:sec)& $(\SI{}{\ensuremath{M_{\odot}}})$ & $(\si{\kelvin})$ & $(\SI{}{\ensuremath{R_{\odot}}})$ & $[L_{\odot}]$& (mag) & (pc) \\
        \hline\hline
        MWC 137 & 06:18:45.5 & +15:16:52.0 & $39.50^{+4.30}_{-4.80}$ & $24000 \pm 500$ & $29.95 \pm 3.80$ & $5.43^{+0.09}_{-0.12}$ & $5.00 \pm 0.00$ & $4597^{+534}_{-508}$ \\
        HD 50083 & 06:51:45.8 & +05:05:04.0 & $12.00^{+0.43}_{-0.56}$ & $17000 \pm 500$ & $13.11 \pm 1.04$ & $4.11^{+0.04}_{-0.05}$ & $1.00 \pm 0.00$ & $980^{+27}_{-28}$ \\
        Z CMa & 07:03:43.2 & -11:33:06.0 & $9.43^{+1.66}_{-3.62}$ & $8500 \pm 500$ & $22.88 \pm 8.76$ & $3.34^{+0.25}_{-0.62}$ & $4.00 \pm 0.05$ & $640^{+291}_{-154}$ \\
        PDS 27 & 07:19:35.9 & -17:39:18.0 & $11.65^{+1.09}_{-1.60}$ & $17500 \pm 3500$ & $14.83 \pm 2.44$ & $4.00^{+0.14}_{-0.14}$ & $5.00 \pm 0.07$ & $2532^{+175}_{-154}$ \\
        HD 76534 & 08:55:08.7 & -43:28:00.0 & $8.61^{+0.37}_{-0.54}$ & $19000 \pm 500$ & $6.10 \pm 0.46$ & $3.73^{+0.05}_{-0.05}$ & $1.00 \pm 0.00$ & $875^{+23}_{-22}$ \\
        PDS 286 & 09:06:00.0 & -47:18:58.0 & $26.08^{+1.41}_{-1.55}$ & $30000 \pm 3000$ & $15.50 \pm 0.83$ & $5.06^{+0.03}_{-0.04}$ & $6.00 \pm 0.00$ & $1780^{+43}_{-41}$ \\
        HD 87643 & 10:04:30.3 & -58:39:52.0 & $16.02^{+3.98}_{-5.23}$ & $16000 \pm 500$ & $21.28 \pm 7.24$ & $4.43^{+0.22}_{-0.48}$ & $2.50 \pm 0.17$ & $1951^{+1807}_{-474}$ \\
        PDS 37 & 10:10:00.3 & -57:02:07.0 & $9.04^{+0.73}_{-0.21}$ & $17500 \pm 3500$ & $7.42 \pm 0.71$ & $3.81^{+0.06}_{-0.06}$ & $5.50 \pm 0.00$ & $1629^{+63}_{-58}$ \\
        \makecell[lt]{VOS 290 \\ {\scriptsize (WRAY 15-821)}} & 11:31:13.3 & -63:50:12.0 & $8.70^{+3.50}_{-1.50}$ & $20600 \pm 4500$ & $5.90 \pm 6.10$ & $3.76^{+0.37}_{-0.27}$ & $3.55 \pm 0.23$ & $2760^{+110}_{-100}$ \\
        Hen 3-938 & 13:52:42.8 & -63:32:49.0 & $43.90^{+4.00}_{-4.00}$ & $31000 \pm 500$ & $20.20 \pm 1.80$ & $5.53^{+0.07}_{-0.08}$ & $5.50 \pm 0.00$ & $5898^{+479}_{-412}$ \\
        \makecell[lt]{VOS 2093 \\ {\scriptsize (WRAY 15-1157)}} & 13:59:29.9 & -61:23:07.7 & $12.60^{+2.00}_{-1.80}$ & $15700 \pm 1100$ & $15.70 \pm 7.30$ & $4.13^{+0.14}_{-0.15}$ & $5.09 \pm 0.05$ & $3360^{+240}_{-210}$ \\
        HD 141926 & 15:54:21.8 & -55:19:44.0 & $16.91^{+1.00}_{-0.88}$ & $28000 \pm 1500$ & $9.84 \pm 0.66$ & $4.60^{+0.05}_{-0.05}$ & $2.50 \pm 0.09$ & $1324^{+32}_{-31}$ \\
        Hen 3-1121 & 15:58:09.6 & -53:51:18.0 & $10.99^{+1.09}_{-1.95}$ & $22000 \pm 500$ & $7.36 \pm 1.55$ & $4.06^{+0.15}_{-0.23}$ & $4.00 \pm 0.00$ & $3057^{+656}_{-594}$ \\
        WRAY 15-1435 & 16:13:06.7 & -50:23:20.0 & $9.69^{+0.31}_{-0.63}$ & $19000 \pm 500$ & $7.93 \pm 0.58$ & $3.87^{+0.04}_{-0.05}$ & $4.00 \pm 0.00$ & $2469^{+129}_{-117}$ \\       
        Hen 3-1191 & 16:27:15.1 & -48:39:27.0 & $9.38^{+0.65}_{-0.00}$ & $24000 \pm 500$ & $4.17 \pm 0.50$ & $3.72^{+0.09}_{-0.11}$ & $4.50 \pm 0.12$ & $1687^{+139}_{-119}$ \\
        V921 Sco & 16:59:06.8 & -42:42:08.0 & $23.47^{+1.11}_{-3.45}$ & $26000 \pm 946$ & $14.31 \pm 2.09$ & $4.93^{+0.10}_{-0.13}$ & $5.50 \pm 0.00$ & $1399^{+73}_{-66}$ \\
        MWC 878 & 17:25:02.7 & -38:43:51.0 & $18.05^{+1.17}_{-0.34}$ & $28000 \pm 500$ & $9.37 \pm 0.65$ & $4.69^{+0.05}_{-0.06}$ & $3.50 \pm 0.00$ & $1788^{+74}_{-69}$ \\
        SAO 185668 & 17:43:55.6 & -22:05:45.0 & $9.03^{+0.84}_{-0.36}$ & $17000 \pm 500$ & $8.87 \pm 0.85$ & $3.77^{+0.06}_{-0.07}$ & $2.00 \pm 0.00$ & $1469^{+40}_{-38}$ \\
        MWC 593 & 17:49:10.2 & -24:14:21.0 & $9.00^{+0.28}_{-0.15}$ & $15000 \pm 500$ & $10.44 \pm 0.78$ & $3.70^{+0.03}_{-0.03}$ & $2.50 \pm 0.00$ & $1389^{+46}_{-43}$ \\
        HD 313571 & 18:01:07.2 & -22:15:04.0 & $9.54^{+0.46}_{-0.54}$ & $16000 \pm 500$ & $10.26 \pm 0.86$ & $3.79^{+0.05}_{-0.05}$ & $2.50 \pm 0.00$ & $1469^{+48}_{-45}$ \\
        \makecell[lt]{VOS 1600 \\ {\scriptsize (UCAC4 382-102367)}} & 18:20:58.1 & -13:40:32.4 & $11.20^{+1.80}_{-1.40}$ & $22500 \pm 2500$ & $7.30 \pm 6.50$ & $4.09^{+0.17}_{-0.18}$ & $4.37 \pm 0.11$ & $1867^{+55}_{-52}$ \\
        \makecell[lt]{VOS 1034 \\ {\scriptsize (SS 369)}} & 18:22:44.2 & -15:33:09.0 & $10.30^{+4.50}_{-2.80}$ & $20000 \pm 5000$ & $8.00 \pm 7.00$ & $3.97^{+0.33}_{-0.42}$ & $5.33 \pm 0.23$ & $1735^{+68}_{-63}$ \\
        MWC 297 & 18:27:39.5 & -03:49:52.0 & $19.98^{+0.06}_{-0.45}$ & $24500 \pm 1500$ & $12.05 \pm 0.61$ & $4.78^{+0.03}_{-0.03}$ & $8.50 \pm 0.00$ & $408^{+5}_{-5}$ \\
        V431 Sct & 18:29:25.7 & -06:04:37.0 & $11.21^{+0.68}_{-0.21}$ & $21000 \pm 500$ & $8.49 \pm 0.56$ & $4.10^{+0.04}_{-0.04}$ & $4.00 \pm 0.00$ & $1694^{+78}_{-72}$ \\
        \makecell[lt]{VOS 1342 \\ {\scriptsize (LkH$\alpha$ 348)}} & 18:34:12.7 & -00:26:21.8 & $12.90^{+2.50}_{-1.90}$ & $22500 \pm 2500$ & $9.00 \pm 8.00$ & $4.27^{+0.19}_{-0.20}$ & $5.93 \pm 0.12$ & $1890^{+100}_{-90}$ \\
        \makecell[lt]{VOS 125 \\ {\scriptsize (THA 14-26)}} & 18:40:55.8 & -05:34:38.1 & $8.20^{+2.00}_{-1.50}$ & $17500 \pm 2500$ & $7.10 \pm 5.10$ & $3.63^{+0.21}_{-0.25}$ & $3.92 \pm 0.11$ & $3110^{+160}_{-140}$ \\
        
        \hline
        \hline
    \end{tabular}
    \begin{minipage}{18cm}
    \vspace{0.25cm}
    \textbf{Notes:} Columns 1 to 3 are the name of the star, right ascension (J2000) and declination (J2000). Columns 4 to 9 are stellar mass, effective temperature, radius, luminosity, extinction, and distance. The listed parameters were derived by \citet{Guzman_2021} except for the "VOS" stars, which come from \citet{Vioque_2022}.
    \end{minipage}
    \end{table}

\onecolumn
    
\begin{table}
    \centering
    
    \fontsize{8pt}{8pt}\selectfont
    \renewcommand\arraystretch{1.3}
    \renewcommand\tabcolsep{2.4pt}
    \caption{Observations}
    \label{tab:observaciones}
    \begin{tabular}{l l l l}
    \toprule
    Name & \makecell{Proposal \\ ID} & \makecell{Observing \\ date} & \makecell{Wavelength \\ coverage}\\
    \midrule
MWC 137 & 112.25DM & 2023-11-14 & UVB-VIS-NIR \\
HD 50083 & 112.25DM & 2024-01-09 & UVB-VIS-NIR \\
Z CMa & 0104.C-0698 & 2020-02-20 & UVB-VIS-NIR \\
PDS 27 & 106.21PV & 2020-11-27 & UVB-VIS-NIR \\
HD 76534 & 084.C-0961 & 2010-01-30 & UVB-VIS \\
PDS 286 & 084.C-0955 & 2009-12-21 & UVB-VIS-NIR \\
HD 87643 & 090.D-0212 & 2013-02-15 & UVB-VIS-NIR \\
PDS 37 & 084.C-0956 & 2010-03-31 & UVB-VIS-NIR \\
VOS 290 & 112.25DM & 2024-01-13 & UVB-VIS-NIR \\
Hen 3-938 & 112.25DM & 2024-02-24 & UVB-VIS-NIR \\
VOS 2093 & 112.25DM & 2024-01-20 & UVB-VIS-NIR \\
HD 141926 & 084.C-0962 & 2010-03-12 & UVB-VIS \\
Hen 3-1121 & 084.C-0952 & 2012-07-06 & UVB-VIS-NIR \\
WRAY 15-1435 & 112.25DM & 2024-03-13 & UVB-VIS \\
Hen 3-1191 & 112.25DM & 2023-10-08 & UVB-VIS-NIR \\
V921 Sco & 084.C-0957 & 2010-03-10 & UVB-VIS-NIR \\
MWC 878 & 107.26FV & 2024-06-14 & UVB-VIS-NIR \\
SAO 185668 & 108.26FV & 2024-06-14 & UVB-VIS-NIR \\
MWC 593 & 106.26FV & 2024-05-23 & UVB-VIS-NIR \\
HD 313571 & 089.C-0874 & 2012-07-06 & UVB-VIS \\
VOS 1600 & 113.26FV & 2024-05-23 & UVB-VIS-NIR \\
VOS 1034 & 111.26FV & 2024-05-22 & UVB-VIS-NIR \\
MWC 297 & 084.C-0953 & 2009-10-06 & UVB-VIS-NIR \\
V431 Sct & 109.26FV & 2024-05-23 & UVB-VIS-NIR \\
VOS 1342 & 112.26FV & 2024-05-23 & UVB-VIS-NIR \\
VOS 125 & 110.26FV & 2024-05-23 & UVB-VIS-NIR \\

    \bottomrule
    \end{tabular}
\end{table}

\setlength{\tabcolsep}{11pt}
\begin{table*}[!htbp]
\centering
\caption{Line Morphology Statistics}
\label{tab:line_estadistica}
\renewcommand{\arraystretch}{1.3}

\begin{tabular}{lccccccc}
\toprule
Line & PC (\%) & IPC (\%) & DP (\%) & E (\%) & A (\%) & F (\%) & $N_{\mathrm{tot}}$ \\
\midrule
HeI (10830)        & 36.36 & 0.00 & 18.18 & 18.18 & 9.09  & 18.18 & 22 \\
HeI (3889)         & 26.92 & 0.00 & 3.85  & 30.77 & 34.62 & 3.85  & 26 \\
... & & & & & & & \\
\midrule
Total fraction   & 0.65 & 0.00 & 0.96 & 0.96 & 0.96 & 0.96 & \\
\bottomrule
\end{tabular}
\vspace{0.25 cm}
\caption*{Note: Column 1 are the studied emission lines, columns 2 to 7 are the percentage of each morphology and column 8 is the total number of stars studied for each line.The bottom row reports the fraction of sources in which each profile type is identified.}
\end{table*}

\setlength{\tabcolsep}{6pt}
\renewcommand{\arraystretch}{1.1}

\begin{table*}[!htbp]
\centering
\scriptsize
\caption{Line Morphology Characterization}
\label{tab:line_profile_characterization}

\begin{tabular}{lcccccccc}
\toprule
Star &
\makecell{HeI \\ (10830)} &
\makecell{HeI \\ (3889)} &
\makecell{HeI \\ (5876)} &
\makecell{HeI \\ (6678)} &
\makecell{H$\alpha$ \\ (6563)} &
\makecell{H$\beta$ \\ (4861)} &
\makecell{H$\gamma$ \\ (4340)} &
\makecell{H$\delta$ \\ (4102)} \\
\midrule
MWC 137  & DP & DP & E & E & E & E & E & E \\
HD 50083 & F  & A  & A & A & E & E & DP & DP \\
... & & & & & & & & \\
\bottomrule
\end{tabular}
\end{table*}

\begin{table*}[!htbp]
\centering
\scriptsize
\fontsize{8pt}{8pt}\selectfont
\setlength{\tabcolsep}{3pt}
\renewcommand{\arraystretch}{1.1}
\caption{Equivalent widths with photospheric correction \(E_{\text{corr}}\) and uncertainties. All EW values are given in \AA; $\Delta m$ values are given in mag.}
\label{tab:EW_corr}

\begin{tabular}{l*{10}{c}}
\toprule
Star &
$\Delta m_J$ &
$\Delta m_H$ &
$\Delta m_K$ &
\makecell{H$\alpha$ \\ (6563)} &
\makecell{H$\beta$ \\ (4861)} &
\makecell{H$\gamma$ \\ (4341)} &
\makecell{H$\delta$ \\ (4102)} &
\makecell{Pa 10-3 \\ (9015)} &
\makecell{Pa 9-3 \\ (9229)} &
\makecell{Pa $\epsilon$ \\ (9546)}\\
\midrule
MWC 137 & $-0.439$ &	$-1.019$ &	$-1.874$ & 
$-308.92 \pm 38.86$ & $-52.60 \pm 5.27$ & $-17.98 \pm 1.80$ & $-9.69 \pm 1.03$ & $-15.51 \pm 1.55$ & $-16.96 \pm 1.70$ & $-18.89 \pm 1.89$ \\
HD 50083 & $-0.03$ &	$-0.209$ &	$-0.529$ &
$-42.91 \pm 5.36$ & $-5.87 \pm 0.59$ & $-2.18 \pm 0.22$ & $-1.44 \pm 0.16$ & $-4.48 \pm 0.45$ & $-4.91 \pm 0.49$ & $-5.84 \pm 0.59$ \\
... & & & & & \\
\bottomrule
\end{tabular}
\end{table*}

\begin{table*}[!htbp]
\centering
\scriptsize
\fontsize{8pt}{8pt}\selectfont
\setlength{\tabcolsep}{5pt}
\renewcommand{\arraystretch}{1.1}
\caption{Measured line fluxes along with their uncertainties. All values are given in units of erg\,cm$^{-2}$\,s$^{-1}$.}
\label{tab:flux}
\begin{tabular}{l*{7}{c}}
\toprule
Star &
\makecell{H$\alpha$\\(6563)\\$\times10^{-11}$} &
\makecell{H$\beta$\\(4861)\\$\times10^{-11}$} &
\makecell{H$\gamma$\\(4341)\\$\times10^{-11}$} &
\makecell{H$\delta$\\(4102)\\$\times10^{-11}$} &
\makecell{Pa 10--3\\(9015)\\$\times10^{-12}$} &
\makecell{Pa 9--3\\(9229)\\$\times10^{-12}$} &
\makecell{Pa $\epsilon$\\(9546)\\$\times10^{-12}$} \\
\midrule
MWC 137 & $99.75 \pm 18.20$ & $36.85 \pm 3.90$ & $18.65 \pm 1.91$ & $11.77 \pm 1.26$ & $13.02 \pm 1.35$ & $16.26 \pm 1.80$ & $13.10 \pm 1.37$ \\
HD 50083 & $29.80 \pm 3.74$ & $10.16 \pm 1.03$ & $5.52 \pm 0.57$ & $4.33 \pm 0.48$ & $11.00 \pm 1.11$ & $10.98 \pm 1.14$ & $11.55 \pm 1.19$ \\
... & & & & & \\
\bottomrule
\end{tabular}
\end{table*}

\begin{table*}[!htbp]
\centering
\scriptsize
\fontsize{8pt}{8pt}\selectfont
\setlength{\tabcolsep}{4pt}
\renewcommand{\arraystretch}{1.1}
\caption{Measured line luminosities along with their uncertainties. All values are expressed as $log(L/L_{\odot})$.}
\label{tab:luminosidad}

\begin{tabular}{l*{7}{c}}
\toprule
Star &
\makecell{H$\alpha$ \\ (6563)} &
\makecell{H$\beta$ \\ (4861)} &
\makecell{H$\gamma$ \\ (4341)} &
\makecell{H$\delta$ \\ (4102)} &
\makecell{Pa 10-3 \\ (9015)} &
\makecell{Pa 9-3 \\ (9229)} &
\makecell{Pa $\epsilon$ \\ (9546)} \\
\midrule
MWC 137 & $2.82 \pm 0.13$ & $2.39 \pm 0.11$ & $2.09 \pm 0.11$ & $1.89 \pm 0.11$ & $0.93 \pm 0.11$ & $1.03 \pm 0.11$ & $0.94 \pm 0.11$ \\
HD 50083 & $0.95 \pm 0.06$ & $0.48 \pm 0.05$ & $0.22 \pm 0.05$ & $0.11 \pm 0.06$ & $-0.48 \pm 0.05$ & $-0.48 \pm 0.05$ & $-0.46 \pm 0.05$ \\
... & & & & & \\
\bottomrule
\end{tabular}
\end{table*}

\begin{table*}[!htbp]
\centering
\scriptsize
\fontsize{8pt}{8pt}\selectfont
\setlength{\tabcolsep}{3pt}
\renewcommand{\arraystretch}{1.}
\caption{Measured FWHM for all the observed hydrogen lines. All values are in km/s}
\label{tab:fwhm}

\begin{tabular}{l*{11}{c}}
\toprule
Star &
\makecell{H$\alpha$ \\ (6563)} &
\makecell{H$\beta$ \\ (4861)} &
\makecell{H$\gamma$ \\ (4341)} &
\makecell{H$\delta$ \\ (4102)} &
\makecell{Pa 10-3 \\ (9015)} &
\makecell{Pa 9-3 \\ (9229)} &
\makecell{Pa ep \\ (9546)} &
\makecell{Pa del \\ (10049)} &
\makecell{Pa $\gamma$ \\ (10938)} &
\makecell{Pa $\beta$ \\ (12818)} &
\makecell{Br $\gamma$ \\ (21661)} \\
\midrule
MWC 137 & $196.01$ & $162.73$ & $166.43$ & $167.99$ & $122.92$ & $112.97$ & $117.52$ & $116.22$ & $114.98$ & $115.26$ & $108.22$ \\
HD 50083 & $270.23$ & $233.02$ & $250.20$ & $274.57$ & $231.25$ & $220.11$ & $191.47$ & $186.58$ & $178.87$ & $175.94$ & $171.20$ \\
... & & & & & & & & & & & \\
\bottomrule
\end{tabular}

\end{table*}

\clearpage

\section{Additional figures}
\label{sec:appendix_3}

\begin{figure}[h]
\centering

\begin{subfigure}[t]{0.49\textwidth}
    \centering
    \includegraphics[width=\linewidth,trim=0.2cm 0.2cm 0.2cm 0.2cm,clip]{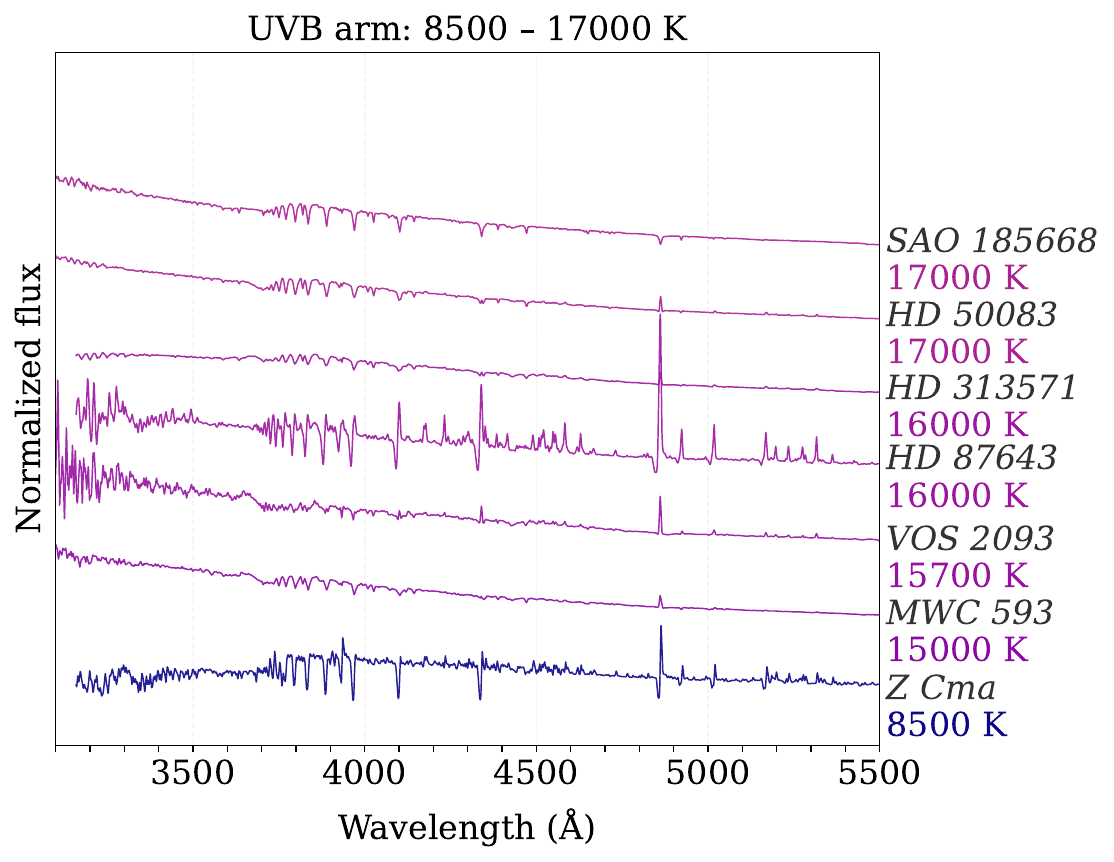}
\end{subfigure}\hfill
\begin{subfigure}[t]{0.49\textwidth}
    \centering
    \includegraphics[width=\linewidth,trim=0.2cm 0.2cm 0.2cm 0.2cm,clip]{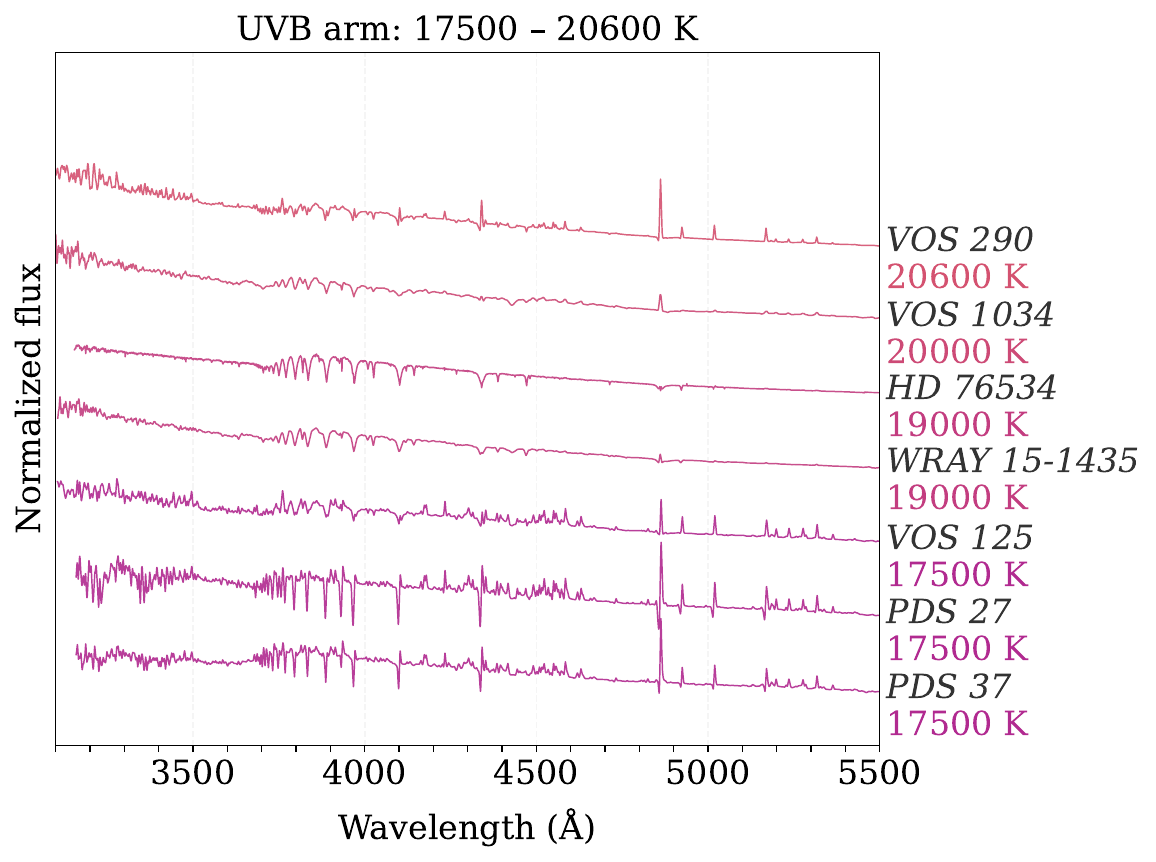}
\end{subfigure}

\end{figure}

\begin{figure}[h]\ContinuedFloat
\centering

\begin{subfigure}[t]{0.49\textwidth}
    \centering
    \includegraphics[width=\linewidth,trim=0.2cm 0.2cm 0.2cm 0.2cm,clip]{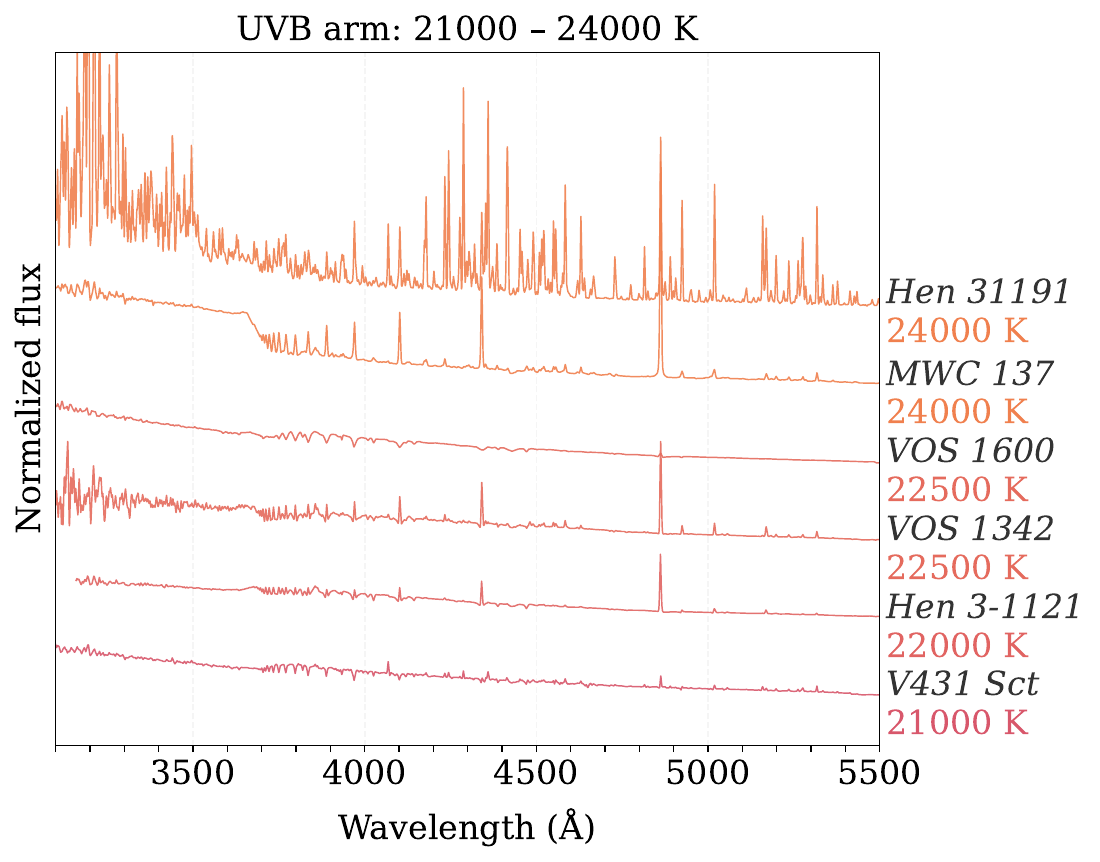}
\end{subfigure}\hfill
\begin{subfigure}[t]{0.49\textwidth}
    \centering
    \includegraphics[width=\linewidth,trim=0.2cm 0.2cm 0.2cm 0.2cm,clip]{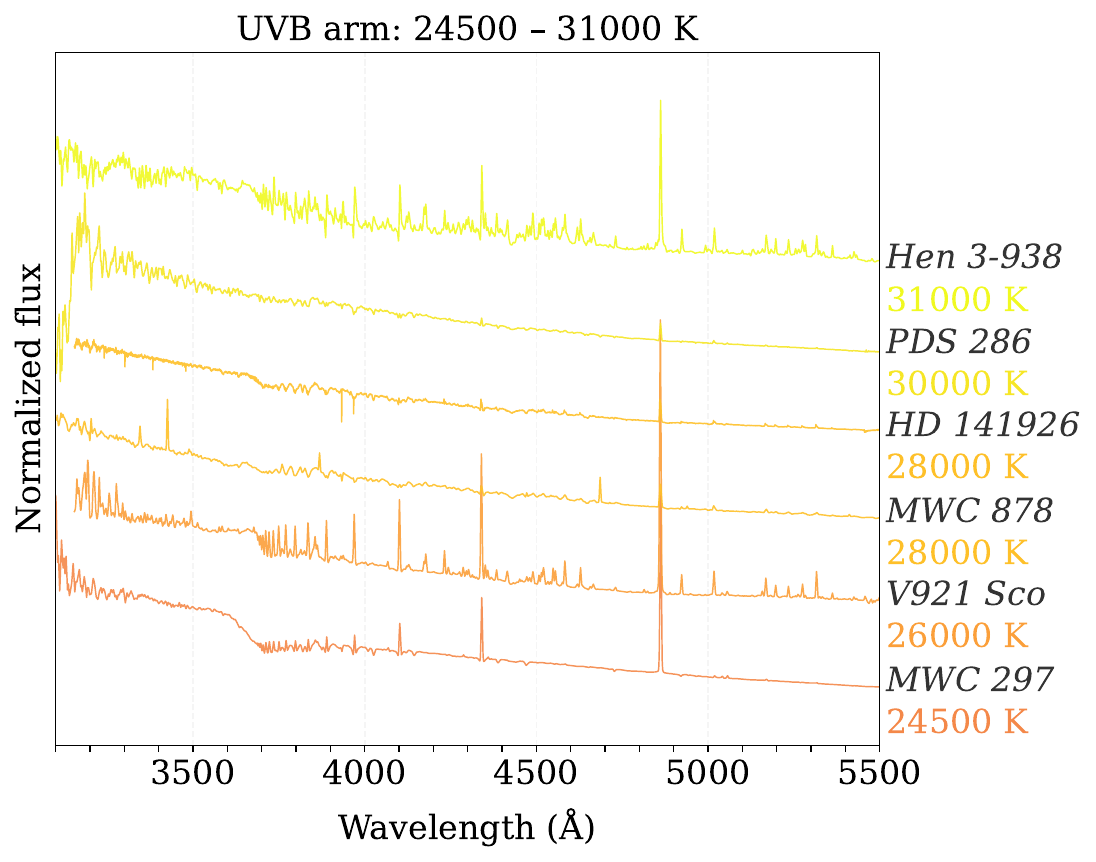}
\end{subfigure}

\end{figure}

\begin{figure}[h]\ContinuedFloat
\centering

\begin{subfigure}[t]{0.49\textwidth}
    \centering
    \includegraphics[width=\linewidth,trim=0.2cm 0.2cm 0.2cm 0.2cm,clip]{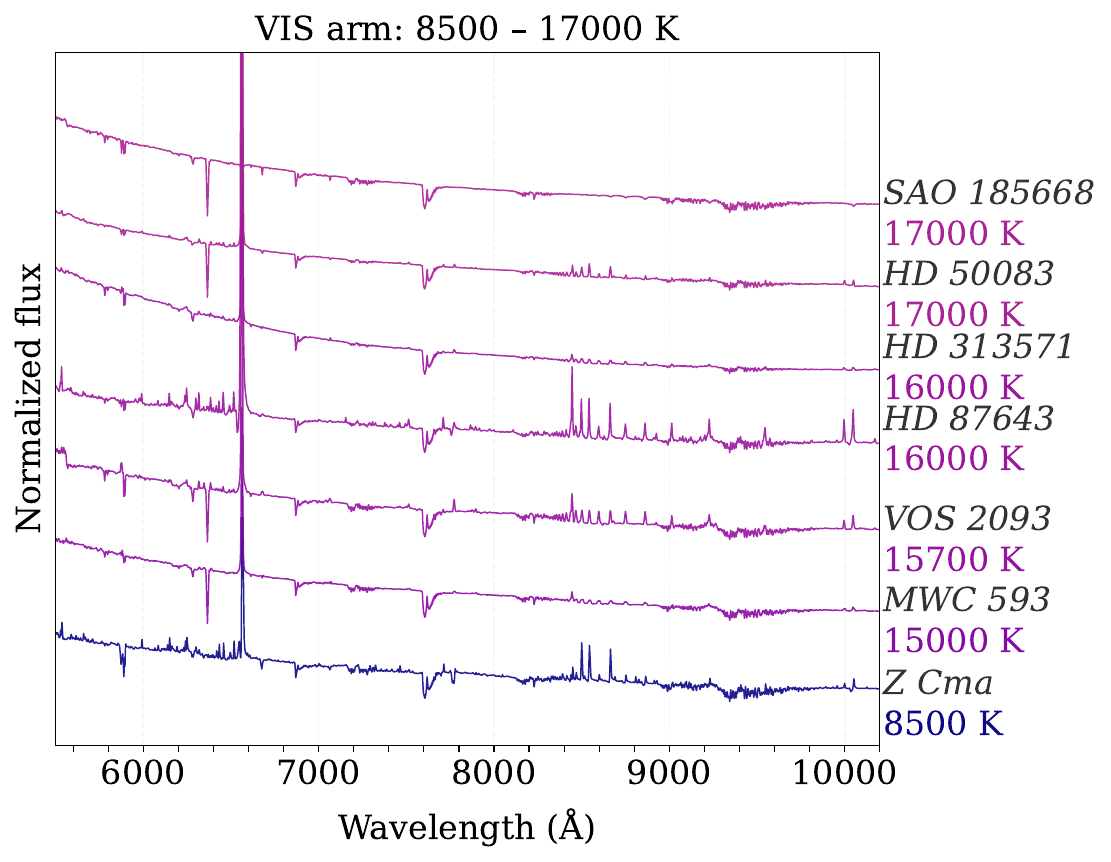}
\end{subfigure}\hfill
\begin{subfigure}[t]{0.49\textwidth}
    \centering
    \includegraphics[width=\linewidth,trim=0.2cm 0.2cm 0.2cm 0.2cm,clip]{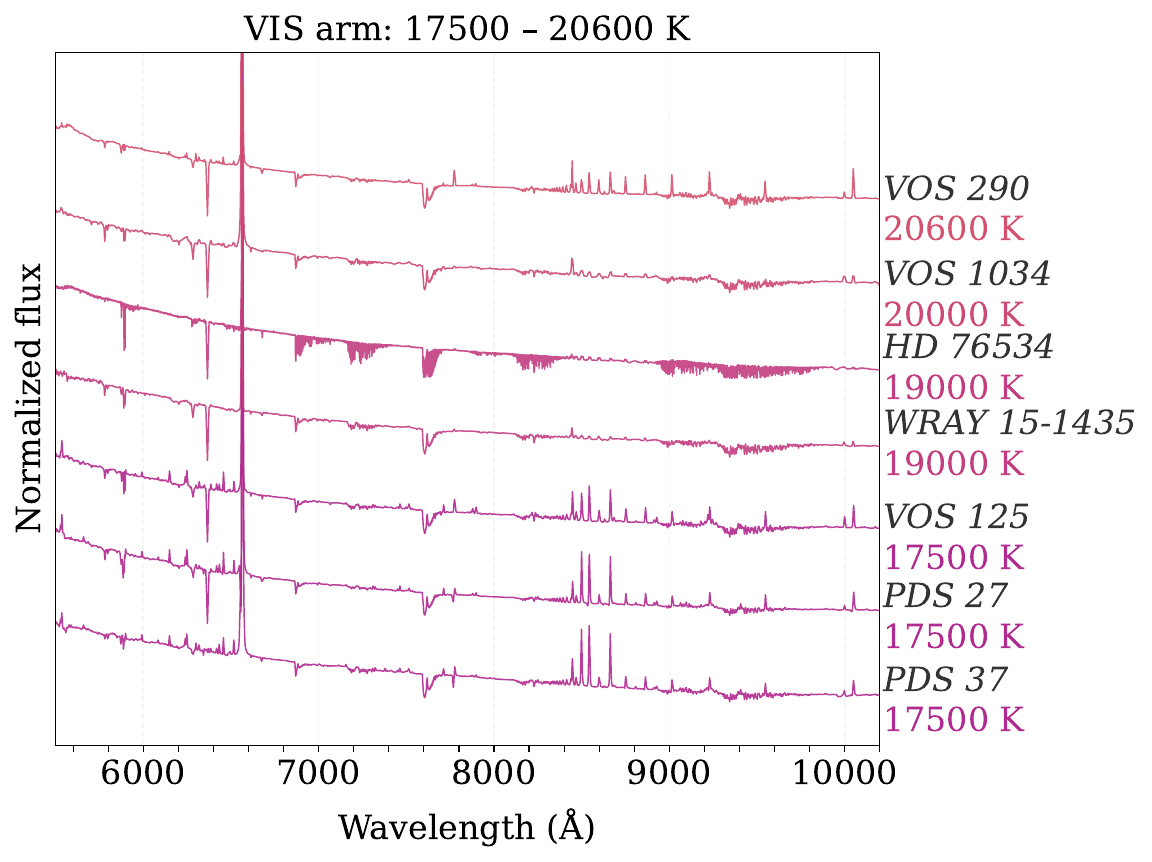}
\end{subfigure}

\end{figure}

\begin{figure}[h]\ContinuedFloat
\centering

\begin{subfigure}[t]{0.49\textwidth}
    \centering
    \includegraphics[width=\linewidth,trim=0.2cm 0.2cm 0.2cm 0.2cm,clip]{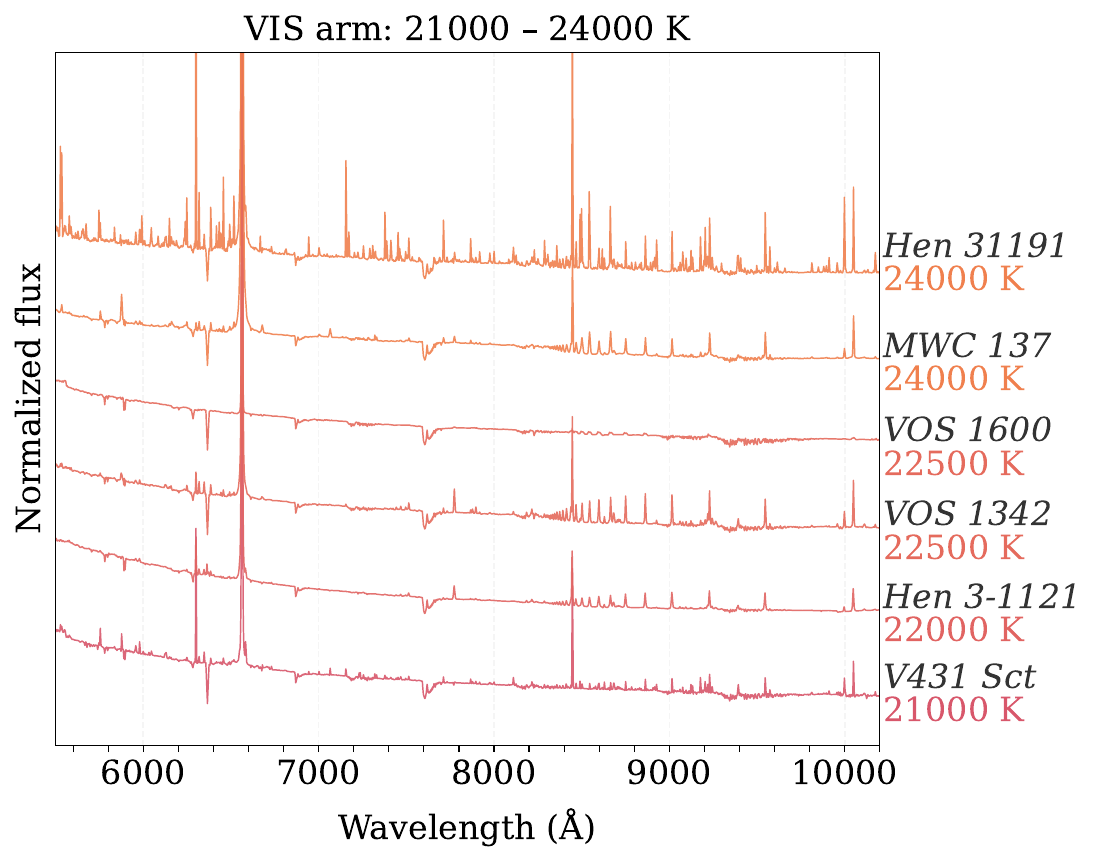}
\end{subfigure}\hfill
\begin{subfigure}[t]{0.49\textwidth}
    \centering
    \includegraphics[width=\linewidth,trim=0.2cm 0.2cm 0.2cm 0.2cm,clip]{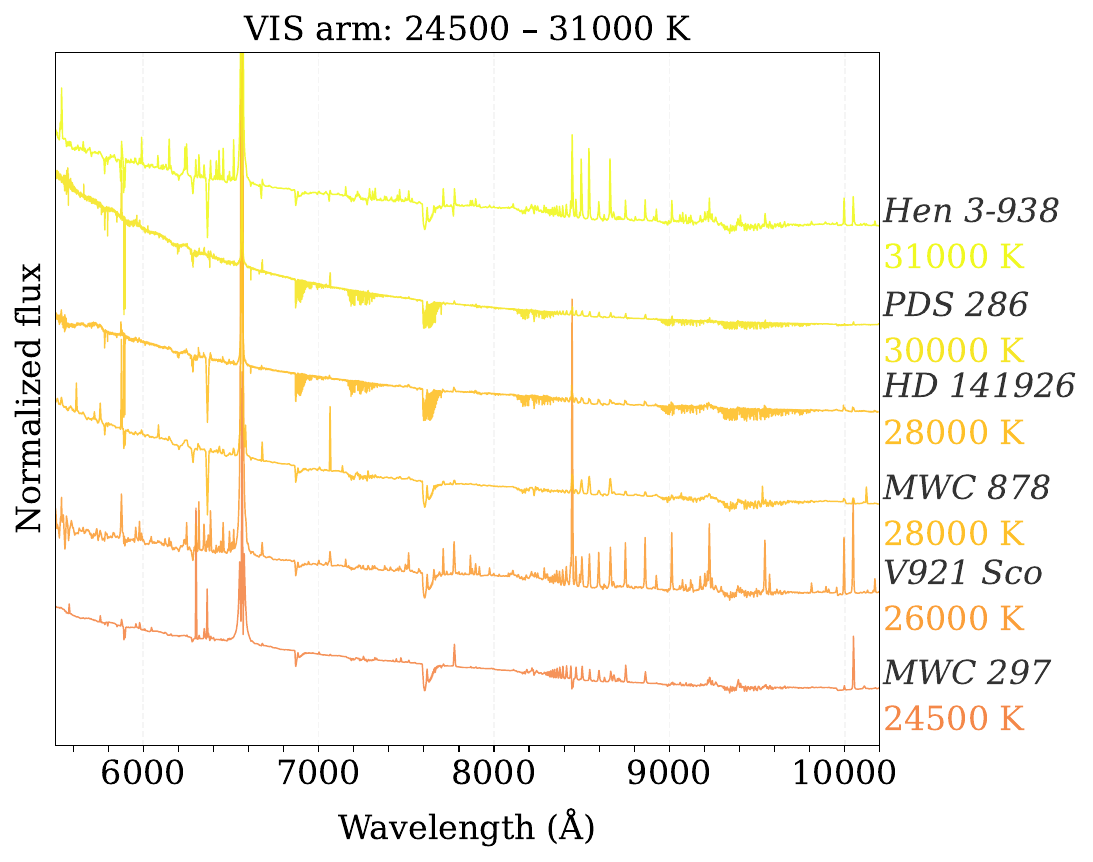}
\end{subfigure}

\end{figure}

\begin{figure}[h]\ContinuedFloat
\centering

\begin{subfigure}[t]{0.49\textwidth}
    \centering
    \includegraphics[width=\linewidth,trim=0.2cm 0.2cm 0.2cm 0.2cm,clip]{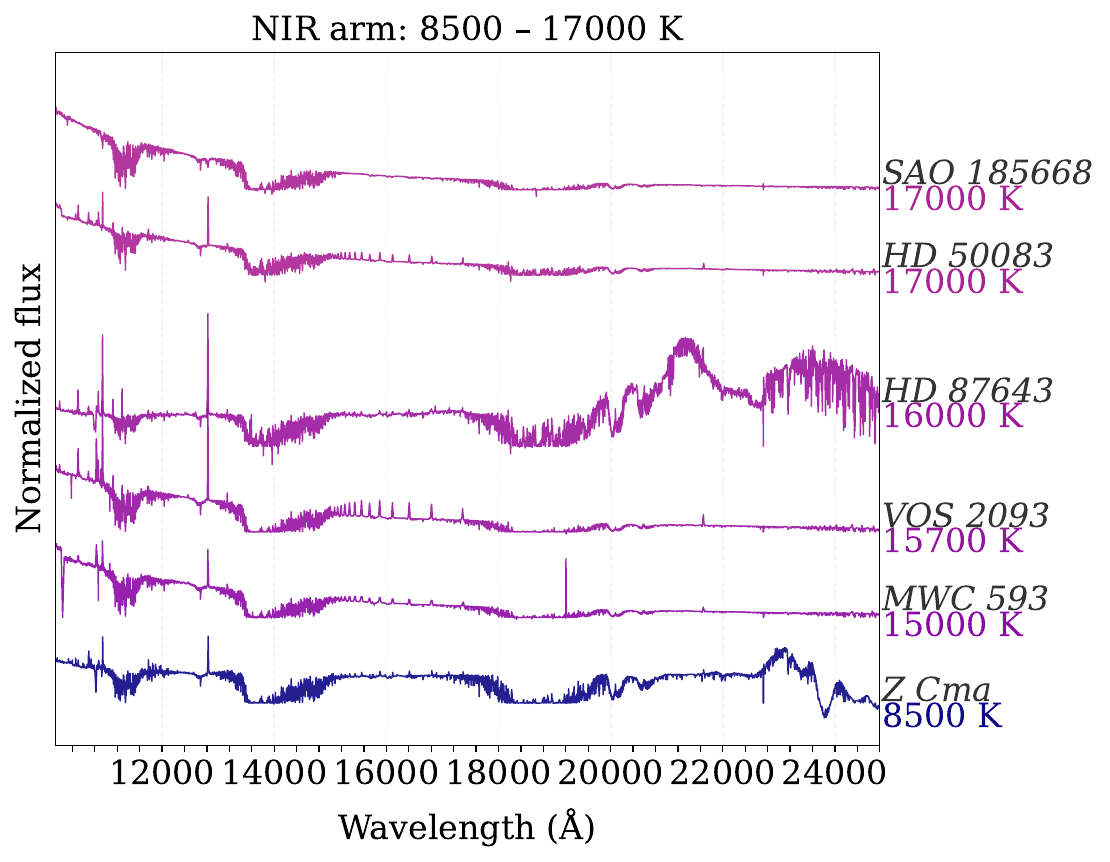}
\end{subfigure}\hfill
\begin{subfigure}[t]{0.49\textwidth}
    \centering
    \includegraphics[width=\linewidth,trim=0.2cm 0.2cm 0.2cm 0.2cm,clip]{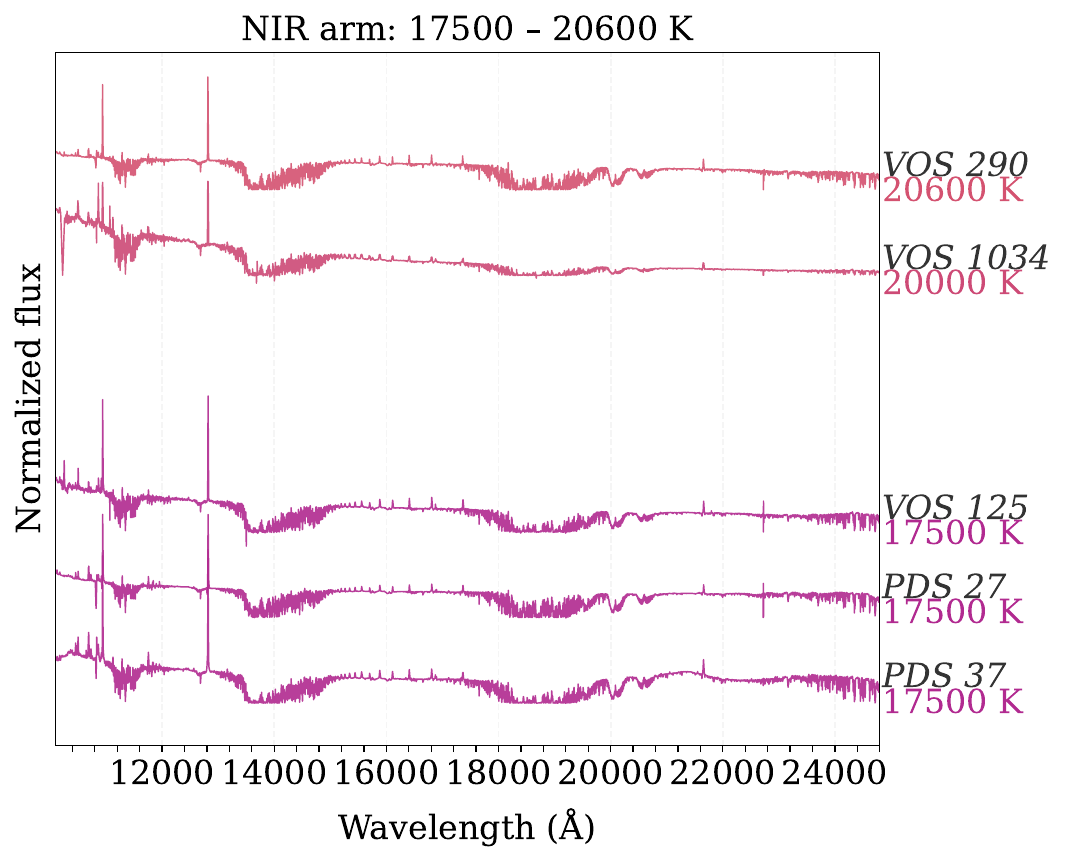}
\end{subfigure}

\end{figure}

\begin{figure}[h]\ContinuedFloat
\centering

\begin{subfigure}[t]{0.49\textwidth}
    \centering
    \includegraphics[width=\linewidth,trim=0.2cm 0.2cm 0.2cm 0.2cm,clip]{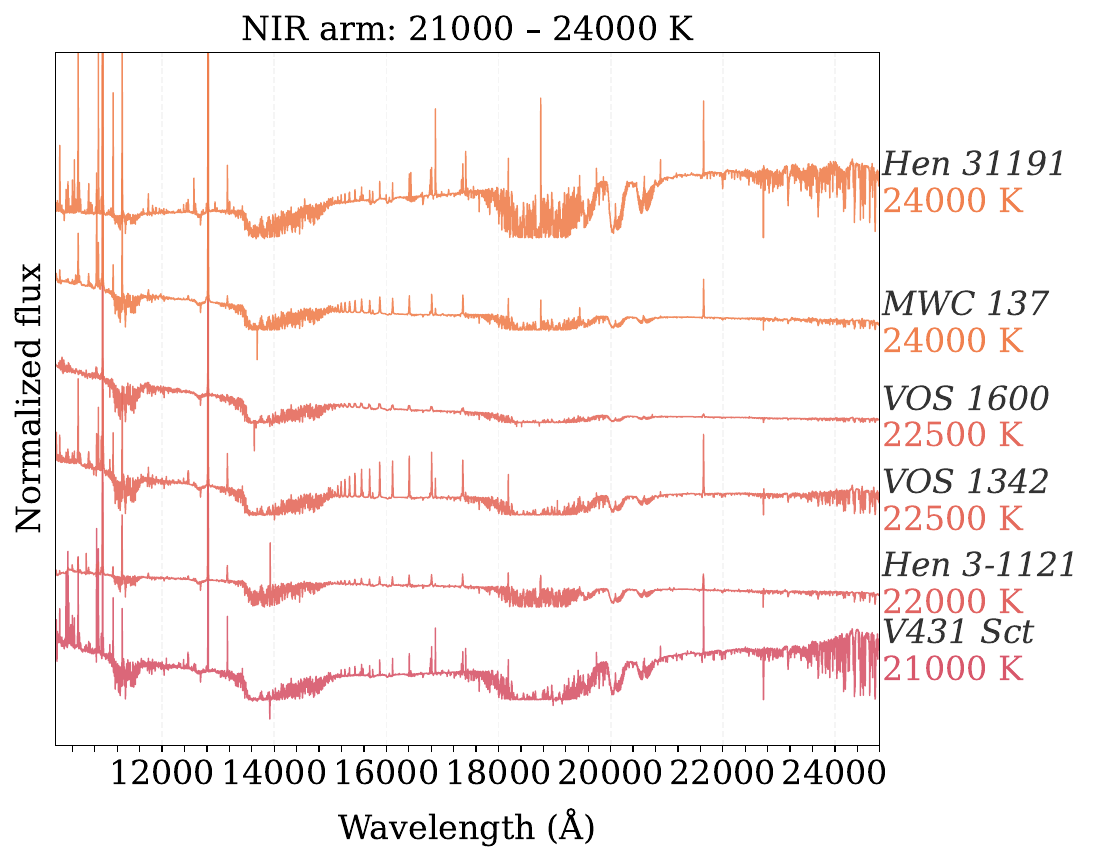}
\end{subfigure}\hfill
\begin{subfigure}[t]{0.49\textwidth}
    \centering
    \includegraphics[width=\linewidth,trim=0.2cm 0.2cm 0.2cm 0.2cm,clip]{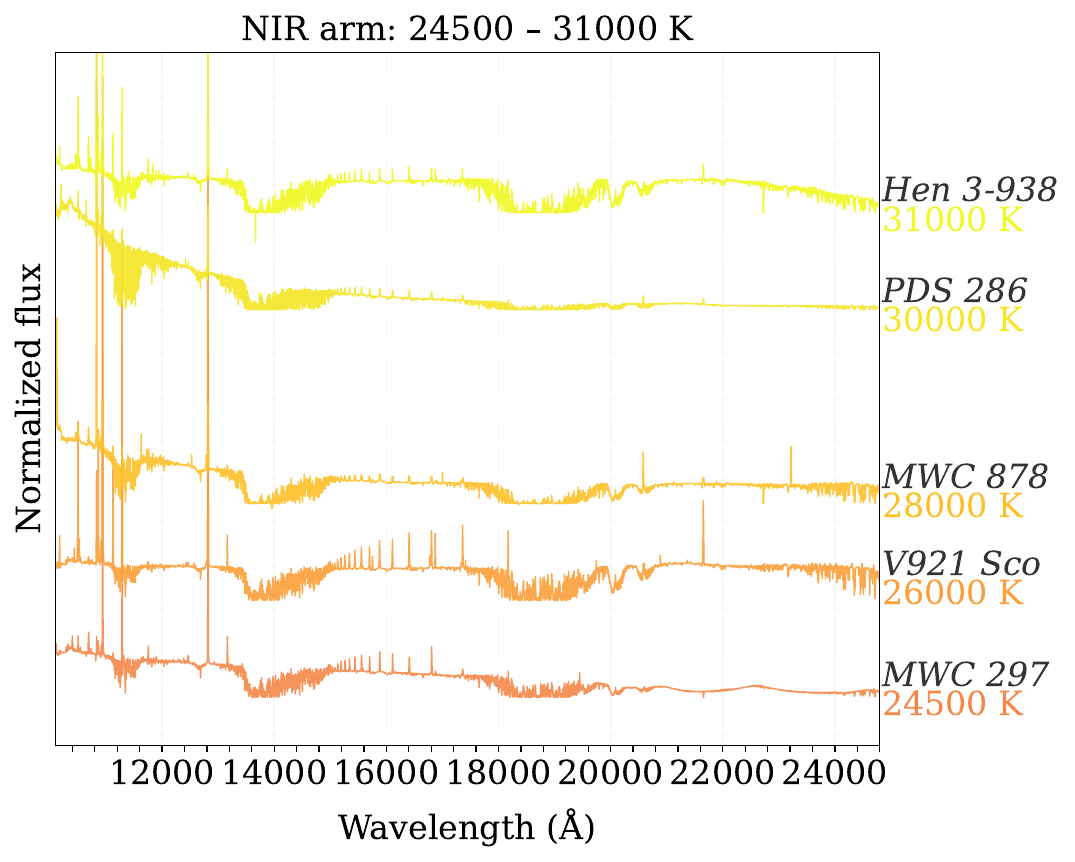}
\end{subfigure}

\caption{Spectra of the full sample ordered by stellar temperature. The first panels correspond to the UVB arm, followed by the VIS and NIR arms.}
\label{fig:espectros_all}

\end{figure}

\begin{figure}[h] 
\centering
\includegraphics[width=\textwidth]{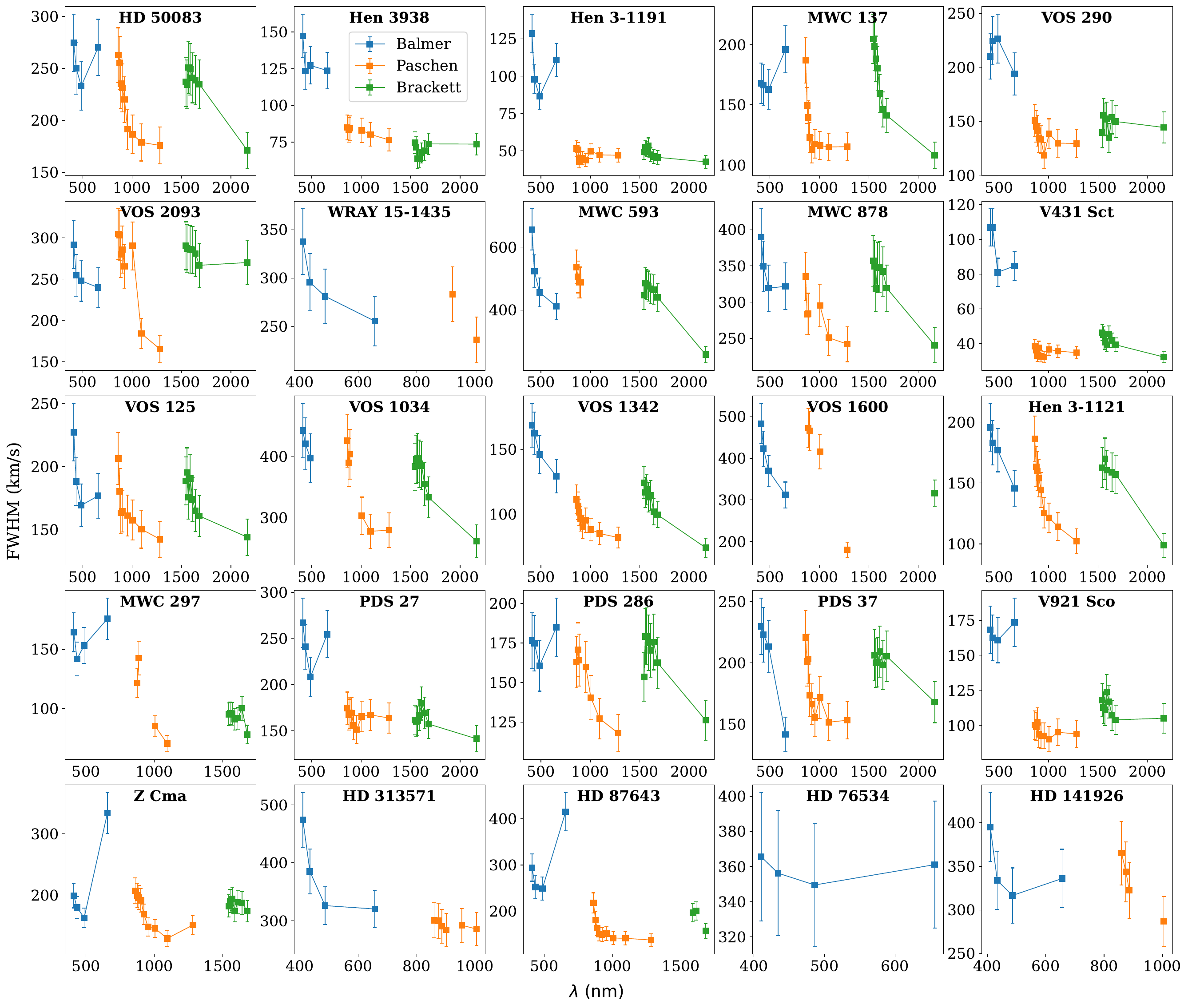}
\caption{Measured FWHM for every target in the sample except SAO 185668 which does not have emission lines. The blue, orange, and green dots represent the values found for the Balmer, Paschen, and Brackett series, respectively.}
\label{fig:FWHM_full}
\end{figure}

\end{appendix}

\end{document}